\pdfoutput=1
\documentclass[preprint,5p,12pt,times]{elsarticle}

\usepackage[utf8]{inputenc}
\usepackage[T1]{fontenc}
\usepackage{amsmath,amssymb}
\usepackage{graphicx}
\usepackage{xcolor}
\usepackage{booktabs}
\usepackage{float}
\usepackage{microtype}
\usepackage{placeins}

\usepackage{siunitx}
\makeatletter\let\ps@pprintTitle\ps@plain\makeatother
\biboptions{sort&compress}

\journal{Spectrochimica Acta Part A: Molecular and Biomolecular Spectroscopy}

\begin{document}

\begin{frontmatter}

\title{Anisotropic Terahertz Lattice Modes of $\alpha$-Benzophenone}

\author{Raiane S. Araújo}
\author{Nicolas M. Kawahala}
\author{Ricardo K. Machado}
\author{Juan S. Rodríguez-Hernández}
\author{Felix~G.~G.~Hernandez\corref{cor1}}
\ead{felixggh@if.usp.br}
\cortext[cor1]{Corresponding author.}

\affiliation{
    organization={Instituto de Física, Universidade de São Paulo},
    city={São Paulo},
    postcode={05508-090},
    state={SP},
    country={Brazil}
}

\begin{abstract}
Benzophenone is the parent compound of nonlinear optical materials and of drugs such as ketoprofen, but the polarization of the lattice modes of its stable $\alpha$ crystal, which lie in the terahertz (THz) range and test lattice-dynamics calculations, has not been resolved. Angle-resolved THz time-domain spectra of a plate-like crystal were recorded over a full rotation between 0.2 and 3.5~THz, and a Jones-matrix analysis disentangled the linear dichroism of each band from the retardance of the birefringent crystal, yielding the in-plane permittivity tensor, which was described by a tensorial Lorentz model. Of the five absorption bands, those at 1.54 and 1.88~THz change in strength with the orientation, with a retardance-corrected linear dichroism of 0.21 and 0.16 along close but not parallel directions, whereas between 1.0 and 1.3~THz retardance accounts for about half of the dichroism seen in co-polarized transmission. The band at 0.32~THz, the oscillator with the largest dielectric strength, instead shifts between 0.29 and 0.37~THz as the crystal rotates. Retardance does not produce this shift, which the model reproduces only with two overlapping components at 0.300 and 0.393~THz with nearly orthogonal polarizations. This band lies below the lowest optical mode calculated for the crystal and, together with the permittivity tensor, provides a benchmark for such calculations.
\end{abstract}


\end{frontmatter}

\section{Introduction}

Weak intermolecular interactions in organic molecular crystals give rise to collective vibrations in the terahertz (THz) range, whose frequencies depend on how the molecules pack~\cite{yin2027elucidating,banks2023investigating,walther2003noncovalent} and which may involve molecular translations and librations coupled to intramolecular deformations~\cite{ge2024study,williams2011terahertz,king2011understanding}. These lattice modes are used to identify polymorphs and to quantify crystallinity in pharmaceutical solids~\cite{bawuah2021advances,strachan2005using}. In an anisotropic crystal, each mode also has its transition dipole along a definite direction, which helps to assign it~\cite{singh2012improved} and, in organic crystals for THz photonics~\cite{jazbinsek2019organic}, makes the absorption depend on polarization and affects the efficiency of THz generation~\cite{li2026terahertz}.

Benzophenone (C$_{13}$H$_{10}$O) is the parent compound of a family of nonlinear optical materials and pharmaceuticals~\cite{surana2018benzophenone}. Its derivatives show second-harmonic generation~\cite{frazier1987secondharmonic,guha1988phasematched}, and electron-donating and electron-accepting substituents can promote intramolecular charge transfer and enhance the optical nonlinearity~\cite{oudar1977hyperpolarizabilities,marder1994large,araujo2024unveiling}. The glass-transition dynamics of ketoprofen, an anti-inflammatory drug derived from benzophenone, were studied by THz time-domain spectroscopy (THz-TDS) and Raman scattering~\cite{shibata2014glass}. The thermodynamically stable $\alpha$ phase of benzophenone crystallizes in the noncentrosymmetric orthorhombic space group $P2_12_12_1$ (point group $D_2$)~\cite{fleischer1968crystal,kutzke2000metastable} and is a natural reference for the THz response of this family.

Most of what is known about the vibrations of crystalline benzophenone comes from infrared and Raman spectroscopy. Far-infrared absorption was measured~\cite{wyncke1971spectres,hineno1975farir,mathur1981farinfrared}, the translational and librational lattice modes were characterized~\cite{ranson1972lowfrequency,ranson1975line}, normal-coordinate calculations aided the assignment of intramolecular vibrations~\cite{blazevic1981vibrational}, and the Raman spectra of the $\alpha$ and $\beta$ phases were compared~\cite{babkov2006raman}. In the $D_2$ factor group, the infrared-active species $B_1$, $B_2$ and $B_3$ are polarized along different crystal axes, and polarized infrared spectra of single crystals assigned most bands to these axes, but only for intramolecular vibrations above \qty{250}{\per\cm}~\cite{menard1973etude}. At lower frequencies, heat-capacity measurements and first-principles calculations point to low-energy optical phonons and lattice anharmonicity, with the lowest optical mode at the $\Gamma$ point calculated at \qty{3.44}{\meV} (\qty{0.83}{\THz})~\cite{krivchikov2022role}. The polarization of these lattice modes has not been measured, and THz-TDS has been applied to benzophenone only in the analysis of mixtures~\cite{jiang2007quantitative}.

THz-TDS records the amplitude and phase of the transmitted field, so a single measurement gives both the refractive index and the extinction coefficient~\cite{neu2018tutorial,koch2023terahertz}. Measured as a function of the crystal orientation, the THz response has been used to assign the vibrational modes of a pharmaceutical single crystal~\cite{sasaki2016single}, to determine the permittivity tensor of anisotropic materials~\cite{arikawa2013review,mosley2017terahertz}, and to show that anisotropic shear modes of a van der Waals mineral can shape THz waves~\cite{kawahala2025shaping}. In a birefringent crystal, however, the co-polarized transmission also carries the retardance between the two eigenmodes~\cite{freitas2025optical}, so the dichroism of the modes must be separated from it.

Here we study a plate-like crystal of $\alpha$-\hspace{0pt}benzophenone by angle-resolved THz-TDS at room temperature, rotating it through a full turn about the beam and recording the co-polarized transmission. A Jones-matrix model fitted at each frequency to all orientations separates the dichroism of the bands from the retardance and gives the in-plane permittivity tensor, which a tensorial Lorentz model describes in terms of the frequency, width, strength and dipole direction of each band. The band frequencies are compared with the Raman spectrum of the same crystal.

\section{Experimental methods}

\subsection{Sample}\label{sec:sample}

\begin{figure*}[!t]
    \centering
    \includegraphics[width=\linewidth]{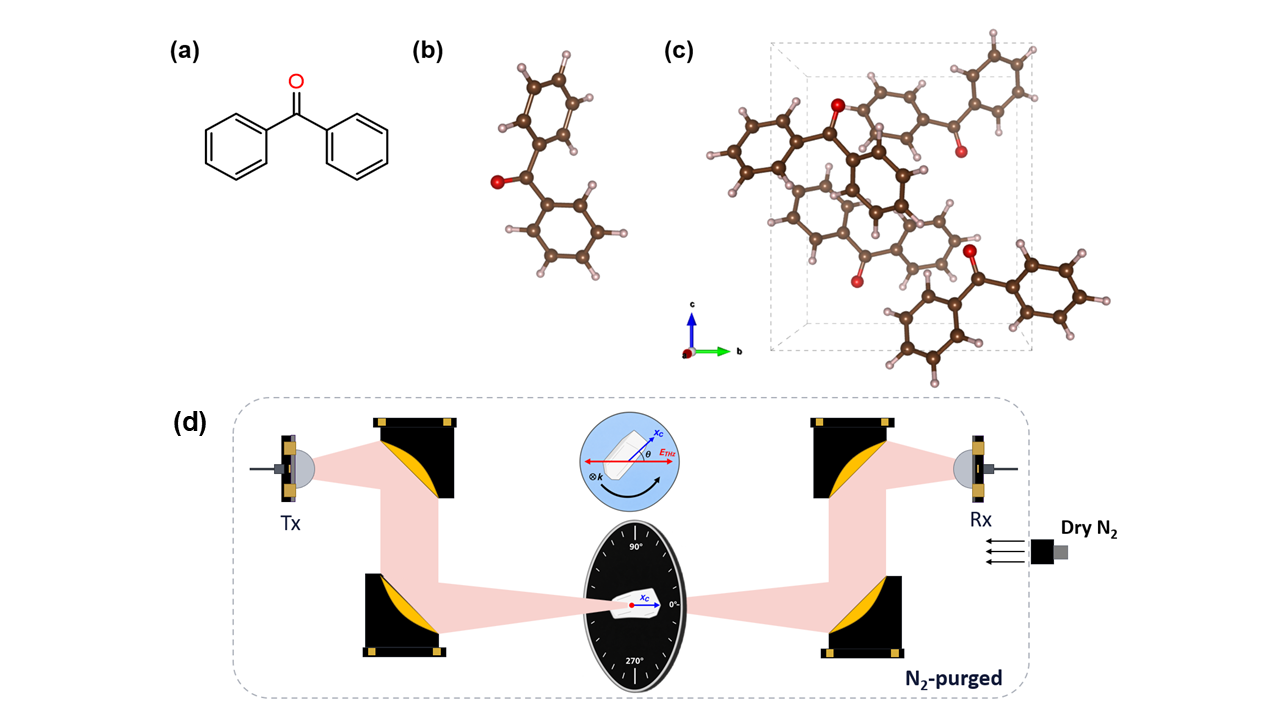}
    \vspace{-6pt}
    \caption{\textbf{Benzophenone crystal and angle-resolved THz-TDS setup.} (a) Molecular structure of benzophenone. (b) Molecular conformation in the crystal. (c) Unit cell of $\alpha$-\hspace{0pt}benzophenone (space group $P2_12_12_1$), viewed along $a$. (d) Schematic of the THz-TDS setup in transmission geometry, showing the terahertz emitter (Tx), off-axis parabolic mirrors, sample on the rotation stage, and detector (Rx) oriented parallel to Tx. The reference direction $x_c$ runs along the long edges of the crystal. The inset shows the sample as seen from the emitter, with the beam entering the page ($\otimes k$). The orientation angle $\theta$ is measured from the incident field $E_\mathrm{THz}$ to $x_c$ and increases counterclockwise as the crystal rotates about the beam axis, so that $\theta = 0$ when $x_c$ is parallel to $E_\mathrm{THz}$.}
    \label{fig:structure}
\end{figure*}

The sample is a plate-like crystal of $\alpha$-\hspace{0pt}benzophenone (C$_{13}$H$_{10}$O; Sigma-Aldrich B9300, CAS No. 119-61-9, ReagentPlus, \qty{99}{\percent} purity), supplied as white flakes and used as received. Figure~\ref{fig:structure}(a)--(c) shows the molecular and crystal structures of the orthorhombic $\alpha$ phase, drawn from the single-crystal neutron diffraction data of Reilly et al.~\cite{reilly2013predicting} (CCDC 943010). The flake measures about $\num{12} \times \qty{8}{\mm}$, with a thickness of \qty{1.50 \pm 0.05}{\mm} measured with a digital caliper. The in-plane reference direction $x_c$ runs along its long edges, as marked on the rotation stage and in the inset of Fig.~\ref{fig:structure}(d).

\subsection{Terahertz time-domain spectroscopy}\label{sec:thzmethods}

The THz-TDS experiment was performed in transmission geometry with a TeraFlash pro spectrometer (TOPTICA Photonics) in the optical configuration of Fig.~\ref{fig:structure}(d). The beam diverging from the emitter antenna (Tx) is collimated by a first off-axis parabolic (OAP) mirror and focused by a second one onto a sample holder with a circular aperture of \qty{3}{\mm} in diameter~\cite{dias2026optimizing}, mounted on a motorized rotation stage. A third and a fourth OAP mirror recollimate the transmitted beam and focus it onto the detector antenna (Rx), oriented parallel to Tx so that only the field component along the incident polarization is detected. The holder was aligned with its aperture centered on the rotation axis, which coincides with the optical axis, and placed in the focal plane, minimizing angle-dependent changes of the transmitted beam. The sample was attached over the aperture, and the waveform transmitted through the empty holder served as the reference. The whole beam path is enclosed in a box continuously purged with dry N$_2$ to suppress water-vapor absorption~\cite{vanexter1989terahertz}.

The measurements were carried out at room temperature. Each waveform was recorded over a \qty{50}{\ps} window with a sampling interval of \qty{0.05}{\ps} and is the average of \num{500} consecutive traces. The laboratory frame $(x, y)$ lies in the plane normal to the beam, with $x$ along the incident polarization. The orientation angle $\theta$ is measured from $x$ to the reference direction $x_c$ of Section~\ref{sec:sample}, increasing counterclockwise as seen from the emitter [inset of Fig.~\ref{fig:structure}(d)]. The sample was rotated about the beam axis from $\theta = \qty{0}{\degree}$ to \qty{360}{\degree} in steps of \qty{15}{\degree}, with a measurement at each stop.

\subsection{Data analysis}\label{sec:analysismethods}

The sample and reference waveforms were processed following the procedure described in Ref.~\cite{marulanda2025windowing} (Note~S1). Each waveform was multiplied by a Gaussian window ($\sigma = \qty{5}{\ps}$, Fig.~S1) centered on its main peak to suppress the internal echo of the sample, then zero-padded to
\qty{200}{\ps} and Fourier transformed. The complex transmission $T(\nu,\theta) = E_\mathrm{sam}(\nu,\theta)/E_\mathrm{ref}(\nu)$, the ratio of the sample and reference spectra at the orientation angle $\theta$ defined in Section~\ref{sec:thzmethods}, was inverted for the complex refractive index $\tilde{n}=n+i\kappa$ assuming single-pass transmission through a slab at normal incidence~\cite{neu2018tutorial}:
\begin{equation}\label{eq:n}
    n(\nu,\theta) = 1 + \frac{c\,\varphi(\nu,\theta)}{\omega d},
\end{equation}
\begin{equation}\label{eq:kappa}
    \kappa(\nu,\theta) = \frac{c}{\omega d}\,\ln\!\left[\frac{4n(\nu,\theta)}{[n(\nu,\theta)+1]^2\,|T(\nu,\theta)|}\right],
\end{equation}
where $\omega=2\pi\nu$, $c$ is the speed of light, $d$ is the sample thickness and $\varphi(\nu,\theta)$ is the unwrapped phase of $T$~\cite{jepsen2019phase}. The thickness uncertainty propagates to $\delta n \approx (n-1)\,\delta d/d$ and $\delta\kappa \approx \kappa\,\delta d/d$, about \qty{3}{\percent} of $n-1$ and $\kappa$, which changes neither band positions nor the directions of maximum absorption. The analysis is restricted to $0.2$--\qty{3.5}{\THz}, over which the signal-to-noise ratio is sufficient for a reliable extraction of $n$ and $\kappa$.

\begin{figure*}[t]
\centering
\includegraphics[width=\textwidth]{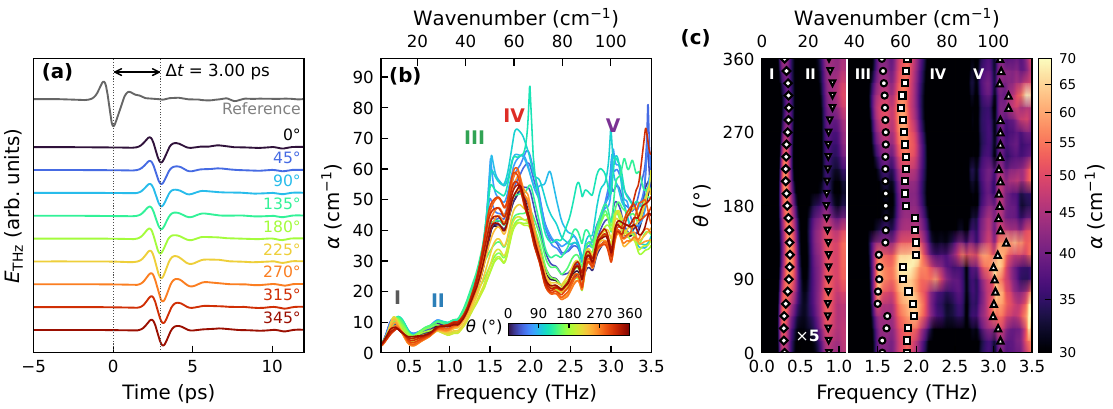}
\caption{\textbf{Angle-resolved terahertz spectra of benzophenone.} (a) THz waveforms transmitted through the empty holder (reference trace) and through the sample at selected orientations, vertically offset; $\Delta t$ is the delay of the sample pulse. (b) Absorption coefficient at all orientations, color-coded by $\theta$, with the five bands labeled I to V. (c) Absorption map versus frequency and $\theta$, with the region below \qty{1.1}{\THz} multiplied by 5; symbols mark the absorption maximum of each band (Table S1). The orientation angle $\theta$ is measured from the incident field to the reference direction $x_c$ [Fig.~\ref{fig:structure}(d)].}
\label{fig:spectra}
\end{figure*}

\section{Results and discussion}

\subsection{Absorption bands and their angular dependence}\label{sec:thzspectra}

Figure~\ref{fig:spectra}(a) shows the THz waveforms transmitted through the sample at representative orientations $\theta$, together with the reference trace. The transmission measured at every orientation was inverted for the complex refractive index $\tilde{n} = n + i\kappa$ (Fig.~S2) as described in Section~\ref{sec:analysismethods}, and the absorption coefficient $\alpha(\nu,\theta) = 4\pi\nu\,\kappa(\nu,\theta)/c$ obtained from its imaginary part is presented in Fig.~\ref{fig:spectra}(b). These spectra show five absorption bands, labeled I to V, near 0.32, 0.84, 1.54, 1.88 and \qty{3.08}{\THz}.

The map of Fig.~\ref{fig:spectra}(c) provides a different view of the same absorption spectra, highlighting how each band changes with orientation (Note~S2). The maximum of band I moves between about 0.29 and \qty{0.37}{\THz} with a period of \qty{180}{\degree}, whereas that of band II varies irregularly between 0.835 and \qty{0.915}{\THz}. Bands III and IV change markedly in strength with the same period, absorbing most near \qty{90}{\degree} and \qty{270}{\degree} and least near \qty{0}{\degree} and \qty{180}{\degree}. Their maxima jump between two groups of positions that do not repeat after half a turn, which reflects the overlap of the two bands and noise near their flat tops. Near the upper edge of the window, the maximum of band V also varies irregularly with $\theta$, between 3.00 and \qty{3.20}{\THz}. Bands I, III and IV therefore stand out for following the orientation with a period of half a turn, band I in frequency and bands III and IV in strength.

\subsection{Effective linear dichroism of bands III and IV}\label{sec:anisotropy}

The half-turn period with which bands III and IV change in strength is expected for transitions with fixed dipole directions, since a dipole whose in-plane projection lies along $\phi_j$ absorbs as $\cos^2(\theta-\phi_j)$, a constant plus a $\cos 2(\theta-\phi_j)$ term~\cite{menard1973etude}. The absorption was therefore fitted as a function of $\theta$, frequency by frequency, with
\begin{equation}\label{eq:angular}
    \alpha(\nu,\theta) = \bar{\alpha}(\nu) + A_2(\nu)\cos\left[2(\theta-\theta_0(\nu))\right] + \delta\alpha(\nu,\theta),
\end{equation}
where $\bar\alpha(\nu)$ is the orientation average, $A_2(\nu)\geq 0$ is the amplitude of the \qty{180}{\degree}-periodic term, $\theta_0(\nu)$ is the direction of maximum absorption, and $\delta\alpha(\nu,\theta)$ collects the drift accumulated over the rotation and a \qty{360}{\degree}-periodic term, which make the two half-turns differ [Fig.~S4(a)]. At each frequency, the fit thus gives $\theta_0$ together with the maximum and minimum absorption, $\alpha_\mathrm{max,min} = \bar\alpha \pm A_2$, which define the effective linear dichroism, $\mathrm{LD} = (\alpha_\mathrm{max}-\alpha_\mathrm{min})/(\alpha_\mathrm{max}+\alpha_\mathrm{min}) = A_2/\bar\alpha$. The LD is 1 for an isolated transition and decreases when transitions with different dipole directions overlap or when an isotropic background is present.

\begin{figure*}[!t]
    \centering
    \includegraphics{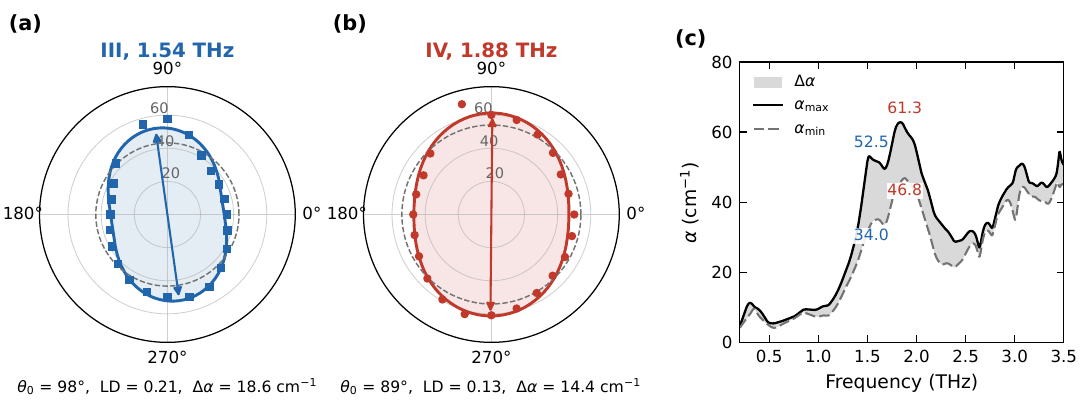}
    \caption{\textbf{Angular fit of the absorption.} (a,b) Polar plots of the absorption at bands III (\qty{1.54}{\THz}) and IV (\qty{1.88}{\THz}) versus the orientation angle $\theta$ (symbols), after subtraction of the drift and \qty{360}{\degree}-periodic terms ($\delta\alpha$ in Eq.~\eqref{eq:angular}), with the fit of Eq.~\eqref{eq:angular} (line). The radial scale is in \unit{\per\cm}, the dashed circle is the orientation average $\bar\alpha$, the arrow marks the direction of maximum absorption $\theta_0$, and the values below each plot are $\theta_0$, the effective linear dichroism LD and the difference $\Delta\alpha$ between maximum and minimum absorption. (c) Maximum and minimum absorption from the fit at each frequency, with $\Delta\alpha$ shaded; the numbers give $\alpha_\mathrm{max}$ and $\alpha_\mathrm{min}$ at bands III (blue) and IV (red).}
    \label{fig:angular}
\end{figure*}

\begin{table*}[!t]
    \centering
    \caption{In-plane anisotropy at the band frequencies. The angular fit of Eq.~\eqref{eq:angular} gives the maximum and minimum absorption, the effective linear dichroism LD and the direction of maximum absorption $\theta_0$. The Jones analysis of Eq.~\eqref{eq:jones} gives the retardance-corrected linear dichroism $\mathrm{LD_{eig}}$, the absorption axis $\theta_a$, along the larger principal value of $\varepsilon_2$, and the birefringence $\Delta n$ between the directions of highest and lowest index. Uncertainties refer to the last digits; ---, not defined where $\mathrm{LD_{eig}}$ or $\Delta n$ is not significant.}
    \label{tab:aniso}
    \begin{tabular}{@{}lccccccc@{}}
        \toprule
        & & \multicolumn{3}{c}{Angular fit, Eq.~\eqref{eq:angular}} & \multicolumn{3}{c}{Jones analysis, Eq.~\eqref{eq:jones}} \\
        \cmidrule(lr){3-5}\cmidrule(l){6-8}
        Band & $\nu$ (THz) & $\alpha_\mathrm{max}$ / $\alpha_\mathrm{min}$ (\unit{\per\cm}) & LD & $\theta_0$ ($^\circ$) & $\mathrm{LD_{eig}}$ & $\theta_a$ ($^\circ$) & $\Delta n$ \\
        \midrule
        I   & 0.32 & 11.1 / 8.8  & 0.11(1) & 42(1)   & 0.10(1) & 18(1) & 0.031(1) \\
        II  & 0.84 & 9.2 / 8.4   & 0.04(2) & 113(11) & 0.01(1) & ---   & 0.012(1) \\
        III & 1.54 & 52.5 / 34.0 & 0.21(2) & 98(4)   & 0.21(2) & 97(2) & 0.011(2) \\
        IV  & 1.88 & 61.3 / 46.8 & 0.13(2) & 89(6)   & 0.16(1) & 83(2) & 0.008(3) \\
        V   & 3.08 & 50.9 / 44.3 & 0.07(2) & 73(10)  & 0.03(5) & ---   & --- \\
        \bottomrule
    \end{tabular}
\end{table*}

The polar plots of Fig.~\ref{fig:angular}(a,b), after subtraction of $\delta\alpha$, show that the absorption of bands III and IV is highest along \qty{98}{\degree} and \qty{89}{\degree}, respectively, and that the pattern of band III is more elongated than that of band IV. Table~\ref{tab:aniso} lists the maximum and minimum absorption, the LD and $\theta_0$ of the five bands. The LD is largest at band III and smaller at band IV, although band IV absorbs more, consistent with overlapping transitions whose dipoles point in different directions. At bands I, II and V it does not exceed 0.11.

Figure~\ref{fig:angular}(c) follows the maximum and minimum absorption across the whole spectrum. They nearly coincide below \qty{1.1}{\THz} ($\Delta\alpha = 2A_2 < \qty{4}{\per\cm}$) and separate across bands III and IV, with $\Delta\alpha$ reaching \qty{18.5}{\per\cm} at band III (52.5 and \qty{34.0}{\per\cm}) and \qty{14.5}{\per\cm} at band IV (61.3 and \qty{46.8}{\per\cm}) before decreasing to \qty{6.6}{\per\cm} at band V. Since $\alpha_\mathrm{min}$ remains large, bands III and IV absorb at all orientations, with a preferred direction.

\subsection{Retardance-corrected linear dichroism and birefringence}\label{sec:jones}

\begin{figure*}[!t]
    \centering
    \includegraphics[width=\textwidth]{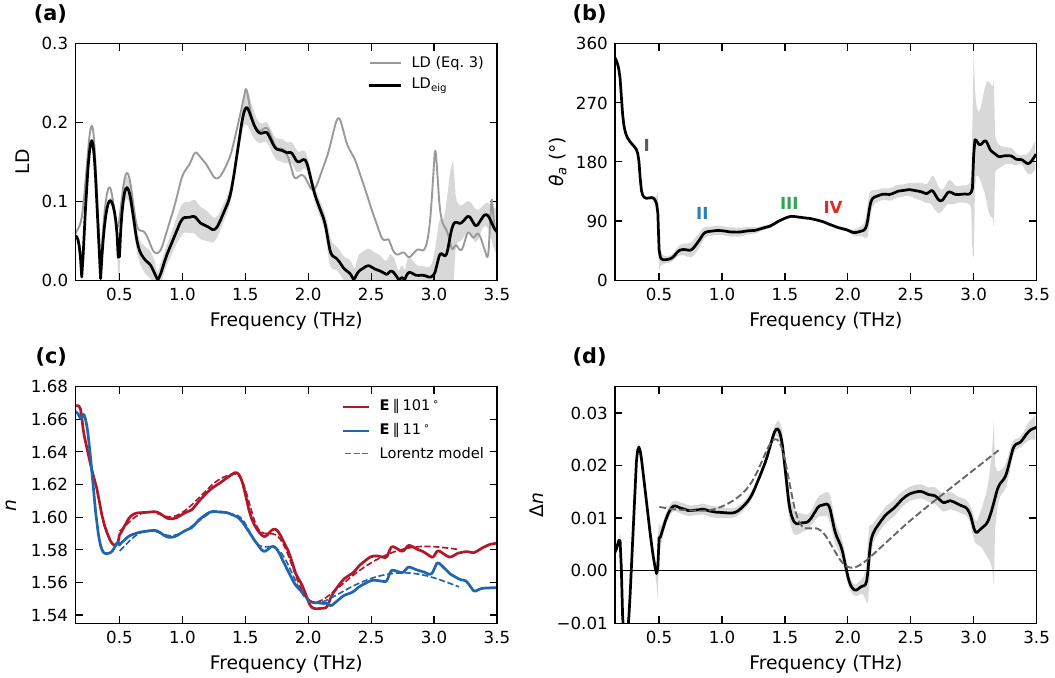}
    \caption{\textbf{Retardance-corrected dichroism and birefringence from the Jones analysis.} (a) Retardance-corrected linear dichroism $\mathrm{LD_{eig}}$ (black) and effective LD of Eq.~\eqref{eq:angular} (gray). (b) Absorption axis $\theta_a$, the direction of the larger principal value of $\varepsilon_2$, with labels I--IV at the dipole directions $\phi_k$ of Table~\ref{tab:oscillators} (none for V, whose dichroism is not significant). (c) Refractive index for the field along \qty{101}{\degree} and \qty{11}{\degree}, the directions of highest and lowest index between 0.6 and \qty{1.0}{\THz}, and (d) their difference $\Delta n$. Dashed lines in (c, d) show the six-oscillator Lorentz model of Eq.~\eqref{eq:lorentz}. Shaded bands give the $\pm1\sigma$ uncertainty.}
    \label{fig:jones}
\end{figure*}

At each frequency, the $\alpha_\mathrm{max}$ and $\alpha_\mathrm{min}$ curves of Fig.~\ref{fig:angular}(c) give the effective LD, shown in gray in Fig.~\ref{fig:jones}(a). This LD, like the absorption from which it derives, was obtained by inverting the co-polarized transmission at each orientation with Eqs.~\eqref{eq:n} and \eqref{eq:kappa}. In a birefringent crystal, the incident field excites two eigenmodes with different refractive indices, which leave the sample with a retardance $\delta = 2\pi\nu\,\Delta n\,d/c$, so both are effective quantities that also contain the retardance. To separate the two effects, the complex transmission at each frequency was fitted as a function of $\theta$ with the Jones-matrix model of the sample (Note~S3),
\begin{equation}\label{eq:jones}
T(\theta) = g(\theta)\left[A + B\cos 2\theta + C\sin 2\theta\right],
\end{equation}
where $A$, $B$ and $C$ are complex and $g(\theta)$ contains the drift and \qty{360}{\degree}-periodic terms. The eigenvalues $t_{a,b} = A \pm \sqrt{B^2+C^2}$ are the transmissions of the two eigenmodes of the crystal, and the eigenvectors give their directions. Inverting $t_a$ and $t_b$ (Note~S3) gives $n_{a,b}$ and $\alpha_{a,b}$, and the retardance-corrected linear dichroism $\mathrm{LD_{eig}} = (\alpha_a-\alpha_b)/(\alpha_a+\alpha_b)$, with $a$ the more absorbing eigenmode.

At bands III and IV, the retardance-corrected $\mathrm{LD_{eig}}$, shown in black in Fig.~\ref{fig:jones}(a), is 0.21(2) and 0.16(1), and lies between 0.18 and 0.21 and between 0.16 and 0.20 depending on the treatment of the \qty{360}{\degree}-periodic term (Note~S3). These values are close to the effective ones, 0.21(2) and 0.13(2), so the anisotropy of these bands is mainly dichroism. Away from these bands, the effective LD has maxima near 1.1, 2.24 and \qty{3.0}{\THz} that are absent from $\mathrm{LD_{eig}}$, and between 1.0 and \qty{1.3}{\THz}, where the absorption is weak, $\mathrm{LD_{eig}}$ ($0.06$--$0.08$) is about half the effective LD. In these regions, the rest of the effective dichroism comes from the retardance.

The eigenmodes also give the in-plane permittivity tensor, $\boldsymbol\varepsilon = \sum_k \tilde n_k^2\,\mathbf v_k\mathbf v_k^{\mathsf T}$ (Note~S3). Figure~\ref{fig:jones}(b) shows the absorption axis $\theta_a$, the direction of the larger principal value of $\varepsilon_2$, which lies along \qty{97}{\degree} at band III and \qty{83}{\degree} at band IV (Table~\ref{tab:aniso}), whereas the effective analysis gives \qty{89}{\degree} for band IV. The in-plane dipole projections of the two bands are therefore close but not parallel, \qty{14}{\degree} apart. Across band IV, $\theta_a$ turns from \qty{88}{\degree} at \qty{1.82}{\THz} to \qty{77}{\degree} at \qty{1.99}{\THz}.

The real part of the tensor sets the directions of highest and lowest refractive index. Figure~\ref{fig:jones}(c) shows the refractive indices along \qty{101}{\degree} and \qty{11}{\degree}, these directions between 0.6 and \qty{1.0}{\THz}, and Fig.~\ref{fig:jones}(d) their difference. The birefringence is about 0.012 in that range and rises to 0.027 near \qty{1.43}{\THz}, just below band III, where $\delta$ reaches \qty{1.2}{\radian}. Along the directions of highest and lowest index at each band frequency, it is 0.031 at band I and decreases from 0.011 at band III to 0.008 at band IV and is not significant at band V (Table~\ref{tab:aniso}).

\subsection{Lorentz oscillators of the permittivity tensor}\label{sec:lorentz}

To obtain the frequency, width, strength and dipole direction of each band, the in-plane permittivity tensor was fitted with a tensorial Lorentz model,
\begin{equation}
\varepsilon_{ij}(\nu) = \varepsilon_{b,ij} + b_{ij}\nu^2
+ \sum_{k=1}^{N} S_{k,ij}\,\frac{\nu_k^2}{\nu_k^2-\nu^2-i\gamma_k\nu},
\label{eq:lorentz}
\end{equation}
where each oscillator has a single frequency $\nu_k$ and width $\gamma_k$ for all components, and the strength tensor
\[
\mathbf{S}_k = \Delta\varepsilon_k
\begin{pmatrix}
1+L_k\cos2\phi_k & L_k\sin2\phi_k\\
L_k\sin2\phi_k & 1-L_k\cos2\phi_k
\end{pmatrix},
\]
of components $S_{k,ij}$ gives its strength $\Delta\varepsilon_k$, dichroism $L_k$ ($0\le L_k\le 1$) and dipole direction $\phi_k$. The term $\varepsilon_b + b\nu^2$ accounts for the modes above the window. The real and imaginary parts of $\varepsilon_{xx}$, $\varepsilon_{yy}$ and $\varepsilon_{xy}$ were fitted simultaneously between 0.2 and \qty{3.5}{\THz} (Fig.~S6) with $N = 6$ oscillators, one for each band and one for a weak component at \qty{1.34}{\THz}, which has no maximum of its own but is required to reproduce the maximum of band III.

\begin{figure*}[t]
    \centering
    \includegraphics{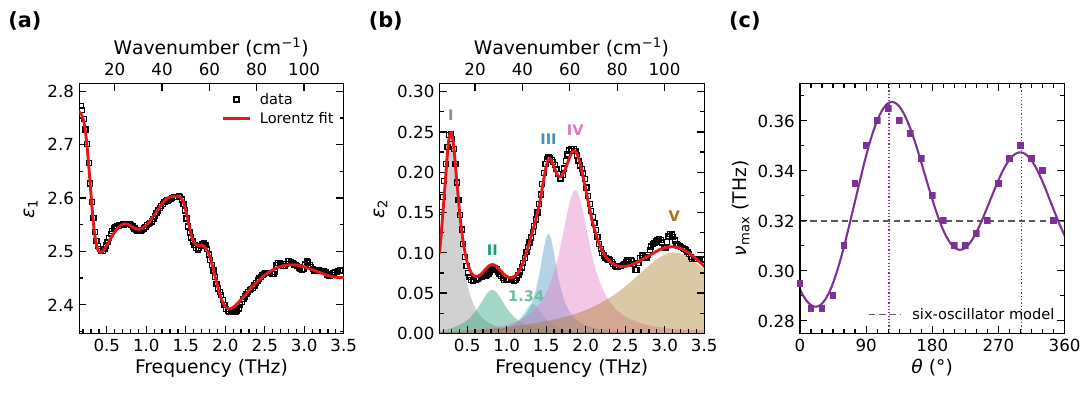}
    \caption{\textbf{Permittivity, oscillators and orientation dependence of band I.} (a) $\varepsilon_1$ and (b) $\varepsilon_2$ averaged over two orthogonal in-plane directions (squares; every second point shown), with the six-oscillator tensorial Lorentz model of Eq.~\eqref{eq:lorentz} (red line), fitted between 0.2 and \qty{3.5}{\THz} and extrapolated below \qty{0.2}{\THz}. Shaded areas in (b) show the contribution of each oscillator, labeled by its band or, for the weak component, by its frequency in THz. The narrow features above \qty{2.5}{\THz} are not reproduced by the model. (c) Frequency of the absorption maximum of band I versus the orientation angle $\theta$ (squares), with a fit (line) whose maxima lie at \qty{121}{\degree} and \qty{301}{\degree} (dotted lines); the dashed line is the maximum obtained from the co-polarized transmission calculated with the six-oscillator model.}
    \label{fig:lorentz}
\end{figure*}

Figure~\ref{fig:lorentz}(a,b) shows $\varepsilon_1$ and $\varepsilon_2$ averaged over two orthogonal in-plane directions, with the model and the contribution of each oscillator, whose parameters are listed in Table~\ref{tab:oscillators}. The five bands of the absorption spectra appear in $\varepsilon_2$, and $\varepsilon_1$ decreases across each of them, most strongly across band I and bands III and IV. The background of the model ($\varepsilon_b = 2.42$) is nearly isotropic, so the birefringence of about 0.012 between 0.6 and \qty{1.0}{\THz} comes from the oscillators inside the window. Table~S2 lists the in-plane averages of $n$, $\kappa$, $\alpha$, $\varepsilon_1$, $\varepsilon_2$ and the loss tangent at the band frequencies and between the bands (Note~S4).

The shaded areas of Fig.~\ref{fig:lorentz}(b) show that the bands overlap strongly. At \qty{1.53}{\THz} the oscillator of band III contributes 0.12 of $\varepsilon_2 = 0.22$, the rest coming from bands IV and V and the \qty{1.34}{\THz} component, so the fitted $\nu_k$ need not coincide with the absorption maxima. The maximum of $\varepsilon_2$ in band I (\qty{0.28}{\THz}) lies below its oscillator frequency (\qty{0.317}{\THz}) because the band is strongly damped ($\gamma_k/\nu_k \approx 0.8$), and band V, at the upper edge of the window, has an effective oscillator frequency of \qty{3.21}{\THz} and is identified by its maximum at \qty{3.08}{\THz}.

On the high-frequency flank of band IV, between 2.0 and \qty{2.2}{\THz}, the data exceed the six-oscillator model [Fig.~\ref{fig:lorentz}(b)]. Splitting bands I and IV into two components each (eight oscillators) improves the fit and places the two components of band IV at 1.82 and \qty{1.99}{\THz}, with dipole directions of \qty{93 \pm 2}{\degree} and \qty{79 \pm 4}{\degree}. These directions bracket the absorption axis at band IV (\qty{83}{\degree}) and account for the turn of $\theta_a$ across the band [Fig.~\ref{fig:jones}(b)]. The components overlap strongly, so Table~\ref{tab:oscillators} lists the six-oscillator parameters and gives the split components in its notes.

Bands II--V and the \qty{1.34}{\THz} component lie within about \qty{0.05}{\THz} of lines in the Raman spectrum of the same crystal (Table~\ref{tab:oscillators} and Note~S5), and the two components of band IV in the split model match the Raman doublet at 1.80 and \qty{2.00}{\THz}. In the $D_2$ factor group, the $B_1$, $B_2$ and $B_3$ modes are active in both infrared and Raman spectra, so these coincidences suggest a common origin.

\begin{table*}[!tbp]
    \centering
    \caption{Six-oscillator tensorial Lorentz model (Eq.~\eqref{eq:lorentz}, fitted between 0.2 and \qty{3.5}{\THz}) and nearest Raman lines. For each oscillator $k$, frequency $\nu_k$, width $\gamma_k$ (FWHM), strength $\Delta\varepsilon_k$, dichroism $L_k$, dipole direction $\phi_k$ and peak height of the oscillator alone, $\varepsilon_{2,\mathrm{peak}} = \Delta\varepsilon_k\,\nu_k/\gamma_k$; nearest Raman line (Note~S5) and its difference $\Delta$ from $\nu_k$. Uncertainties refer to the last digits.}
    \label{tab:oscillators}
    \small\setlength{\tabcolsep}{4pt}
    \begin{tabular}{@{}lccccccccc@{}}
        \toprule
         & \multicolumn{7}{c}{THz-TDS} & \multicolumn{2}{c}{Raman} \\
        \cmidrule(lr){2-8}\cmidrule(l){9-10}
        Oscillator & $\nu_k$ (THz) & $\nu_k$ (\unit{\per\cm}) & $\gamma_k$ (\unit{\per\cm}) & $\Delta\varepsilon_k$ & $L_k$ & $\phi_k$ (\unit{\degree}) & $\varepsilon_{2,\mathrm{peak}}$ & Line (\unit{\per\cm}) & $\Delta$ (\unit{\per\cm}) \\
        \midrule
        I$^{a}$     & 0.317(1)   & 10.6(1)   & 8.6(1)    & 0.186(2)  & 0.088(5) & 22(2)   & 0.228(4)  & ---            & --- \\
        II          & 0.844(6)   & 28.2(2)   & 14.6(7)   & 0.028(1)  & 0.04(1)  & 100(13) & 0.053(3)  & 27.80(3)       & $+0.4(2)$ \\
        1.34$^{b}$  & 1.337(18)  & 44.6(6)   & 10.8(14)  & 0.009(2)  & 0.34(8)  & 39(3)   & 0.036(10) & 42.8(1)        & $+1.8(6)$ \\
        III         & 1.535(4)   & 51.2(1)   & 9.5(7)    & 0.023(3)  & 0.27(2)  & 102(2)  & 0.123(16) & 51.5(1)        & $-0.3(2)$ \\
        IV$^{c}$    & 1.883(3)   & 62.8(1)   & 15.6(4)   & 0.044(2)  & 0.148(6) & 88(1)   & 0.177(7)  & 60.1(2) / 66.7(18) & $+0.6$ / $-0.2$ \\
        V$^{d}$     & 3.206(13)  & 107.0(4)  & 49.5(15)  & 0.046(1)  & 0.009(7) & ---     & 0.099(4)  & 101.29(3)      & $+1.4$ \\
        \bottomrule
    \end{tabular}
    \vspace{2pt}{\footnotesize $^{a}$ Split model, with components at 10.0 and \qty{13.1}{\per\cm} ($\Delta\varepsilon = 0.156$ and 0.016; $\phi = \qty{32}{\degree}$ and \qty{129}{\degree}). $^{b}$ Weak component without a maximum of its own. $^{c}$ Split model, with components at 60.7 and \qty{66.5}{\per\cm} ($\phi = \qty{93 \pm 2}{\degree}$ and \qty{79 \pm 4}{\degree}), from which $\Delta$ is taken. $^{d}$ $\Delta$ from the absorption maximum at \qty{102.7}{\per\cm} (\qty{3.08}{\THz}).\par}
\end{table*}

\subsection{The band at 0.32 THz}\label{sec:lowest}

Band I, the oscillator with the largest dielectric strength ($\Delta\varepsilon = 0.186$), lies below the range of the Raman measurement. Figure~\ref{fig:lorentz}(c) shows the frequency of its absorption maximum versus the orientation angle, which moves between about 0.29 and \qty{0.37}{\THz} with a period of \qty{180}{\degree}, and the fit places its highest frequencies at \qty{121}{\degree} and \qty{301}{\degree}.

The co-polarized transmission calculated from the six-oscillator model, which contains the birefringence of the crystal, and inverted with Eqs.~\eqref{eq:n} and \eqref{eq:kappa} gives a maximum of band I fixed at \qty{0.320}{\THz} (dashed line), so retardance alone does not produce the shift. The split model, with components at 0.300 and \qty{0.393}{\THz} ($\Delta\varepsilon = 0.156$ and 0.016) along \qty{32}{\degree} and \qty{129}{\degree}, reproduces it ($0.305$--\qty{0.365}{\THz}). Band I is therefore described by two overlapping components with nearly orthogonal polarizations, the weaker of which is poorly constrained, and its six-oscillator parameters in Table~\ref{tab:oscillators} are effective. The band also lies below the lowest optical mode calculated at the $\Gamma$ point, at \qty{0.83}{\THz}~\cite{krivchikov2022role}, which falls close to band II.

\section{Conclusions}

Angle-resolved THz time-domain spectroscopy of a plate-like crystal of $\alpha$-\hspace{0pt}benzophenone, combined with a Jones-matrix analysis of the co-polarized transmission, separates the linear dichroism of its lattice modes from the retardance of the birefringent crystal and gives the in-plane permittivity tensor between 0.2 and \qty{3.5}{\THz}. The bands at 1.54 and \qty{1.88}{\THz} change in strength with the orientation, with a retardance-corrected linear dichroism of 0.21 and 0.16 and in-plane dipole projections that are close but not parallel. Away from these bands, the retardance accounts for about half of the dichroism measured between 1.0 and \qty{1.3}{\THz}, and the birefringence of about 0.012 between 0.6 and \qty{1.0}{\THz} arises from the oscillators inside the window.

The band at \qty{0.32}{\THz}, the oscillator with the largest dielectric strength, is the only one whose frequency follows the orientation, moving between 0.29 and \qty{0.37}{\THz} with a period of half a turn. Retardance does not produce this shift, which the tensorial Lorentz model reproduces only with two overlapping components, at 0.300 and \qty{0.393}{\THz}, with nearly orthogonal polarizations. This band lies below both the range of the Raman measurement and the lowest optical mode calculated at the $\Gamma$ point (\qty{0.83}{\THz}), whereas the bands above \qty{0.8}{\THz} have Raman counterparts. Its two components, together with the permittivity tensor and the angle-resolved spectra, therefore provide a benchmark for lattice-dynamics calculations of $\alpha$-\hspace{0pt}benzophenone.

\section*{CRediT authorship contribution statement}
\textbf{Raiane S. Ara\'ujo:} Conceptualization (lead), Investigation (equal), Formal analysis (lead), Software (lead), Visualization (lead), Writing -- original draft (lead). \textbf{Nicolas M. Kawahala:} Formal analysis (supporting), Methodology (supporting), Writing -- review \& editing (lead). \textbf{Ricardo K. Machado:} Investigation (equal), Methodology (lead).
\textbf{Juan S. Rodr\'iguez-Hern\'andez:} Investigation (supporting).
\textbf{Felix G. G. Hernandez:} Conceptualization (supporting), Resources (lead), Supervision (lead), Funding acquisition (lead), Project Administration (lead), Writing -- review \& editing (supporting).

\section*{Declaration of competing interest}
The authors declare that they have no known competing financial interests or personal relationships that could have appeared to influence the work reported in this paper.

\section*{Declaration of generative AI and AI-assisted technologies in the manuscript preparation process}
During the preparation of this work the authors used Claude (Anthropic) in order to assist with the data-analysis
code and with the editing of the text. After using this tool, the authors reviewed and edited the
content as needed and take full responsibility for the content of the published article.

\section*{Acknowledgements}
We thank Mayra S. S. Pinheiro for providing the studied sample.
This work was supported by the São Paulo Research Foundation (FAPESP) under Grant Nos. 2021/12470-8, 2023/04245-0, 2023/16742-8, and 2026/15952-7. R.S.A. acknowledges financial support through Project No.~2025/1204,
awarded under the 1st Joint Call between the University of São Paulo
(USP) and the Brazilian Center for Research in Energy and Materials
(CNPEM). J.S.R.-H. acknowledges FAPESP Grant No. 2026/30234-3. R.K.M. and F.G.G.H. acknowledge support from the National Council for Scientific and Technological Development (CNPq) Grant Nos. 132745/2025-9 and 306550/2023-7, respectively. The authors gratefully acknowledge the support of the Radiation Technology Center (CTR) at IPEN/CNEN in conducting the Raman spectroscopy experiments. The microRaman spectrometer (XploRA-PLUS) was funded by the Brazilian Funding Agency for Studies and Projects (Finep), under Grant No. 01.18.0073.00, and by the Nuclear and Energy Research Institute (IPEN) through the Intercenters Program, under Grant No. 2020.06.35.

\section*{Data availability}
The data that support the findings of this study are available from the corresponding author upon reasonable request.

\appendix

\section*{Appendix A. Supplementary data}
Supplementary data to this article are given after the references: the data processing and the optical coefficients at every orientation (Note~S1; Figs.~S1 and S2), the orientation dependence of the bands, with their absorption maxima (Note~S2; Table~S1, Figs.~S3 and S4), the Jones-matrix model, its fits and the permittivity tensor (Note~S3; Figs.~S5 and S6), the in-plane averages of the optical coefficients (Note~S4; Table~S2) and the low-frequency Raman spectrum (Note~S5; Fig.~S7).

\bibliographystyle{elsarticle-num}
\bibliography{references}

@article{yin2027elucidating,
  title = {Elucidating the Structure--Crystal Packing--Weak Interaction--Collective Vibration Relationship Governing Terahertz Spectral Fingerprints of Vitamin {{C}} Stereoisomers},
  author = {Yin, Xianhua and Tian, Yishan and Liu, Jiakai and Sun, Ao and Zhang, Huo},
  year = 2027,
  journal = {Spectrochimica Acta Part A: Molecular and Biomolecular Spectroscopy},
  volume = {367},
  pages = {129051},
  doi = {10.1016/j.saa.2026.129051}
}

@article{banks2023investigating,
  title = {Investigating the Function and Design of Molecular Materials through Terahertz Vibrational Spectroscopy},
  author = {Banks, Peter A. and Kleist, Elyse M. and Ruggiero, Michael T.},
  year = 2023,
  journal = {Nature Reviews Chemistry},
  volume = {7},
  pages = {480--495},
  doi = {10.1038/s41570-023-00487-w}
}

@article{walther2003noncovalent,
  title = {Noncovalent Intermolecular Forces in Polycrystalline and Amorphous Saccharides in the Far Infrared},
  author = {Walther, Markus and Fischer, Bernd M. and Uhd Jepsen, P.},
  year = 2003,
  journal = {Chemical Physics},
  volume = {288},
  pages = {261--268},
  doi = {10.1016/S0301-0104(03)00031-4}
}

@article{ge2024study,
  title = {Study of Low-Frequency Spectroscopic Characteristics of {$\gamma$}-Aminobutyric Acid with {{THz}} and Low-Wavenumber {{Raman}} Spectroscopy},
  author = {Ge, Meilan and Wang, Yuye and Zhang, Feng and Wang, Zelong and Li, Haibin and Xu, Degang and Yao, Jianquan},
  year = 2024,
  journal = {Spectrochimica Acta Part A: Molecular and Biomolecular Spectroscopy},
  volume = {305},
  pages = {123550},
  doi = {10.1016/j.saa.2023.123550}
}

@article{williams2011terahertz,
  title = {Terahertz Spectroscopy of Enantiopure and Racemic Polycrystalline Valine},
  author = {Williams, Michael R. C. and True, Alan B. and Izmaylov, Artur F. and French, Timothy A. and Schroeck, Konstanze and Schmuttenmaer, Charles A.},
  year = 2011,
  journal = {Physical Chemistry Chemical Physics},
  volume = {13},
  pages = {11719},
  doi = {10.1039/c1cp20594c}
}

@article{king2011understanding,
  title = {Understanding the {{Terahertz Spectra}} of {{Crystalline Pharmaceuticals}}: {{Terahertz Spectroscopy}} and {{Solid-State Density Functional Theory Study}} of ({{S}})-(+)-{{Ibuprofen}} and ({{RS}})-{{Ibuprofen}}},
  shorttitle = {Understanding the {{Terahertz Spectra}} of {{Crystalline Pharmaceuticals}}},
  author = {King, Matthew D. and Buchanan, William D. and Korter, Timothy M.},
  year = 2011,
  journal = {Journal of Pharmaceutical Sciences},
  volume = {100},
  pages = {1116--1129},
  doi = {10.1002/jps.22339}
}

@article{bawuah2021advances,
  title = {Advances in Terahertz Time-Domain Spectroscopy of Pharmaceutical Solids: {{A}} Review},
  shorttitle = {Advances in Terahertz Time-Domain Spectroscopy of Pharmaceutical Solids},
  author = {Bawuah, Prince and Zeitler, J. Axel},
  year = 2021,
  journal = {TrAC Trends in Analytical Chemistry},
  volume = {139},
  pages = {116272},
  doi = {10.1016/j.trac.2021.116272}
}

@article{strachan2005using,
  title = {Using {{Terahertz Pulsed Spectroscopy}} to {{Quantify Pharmaceutical Polymorphism}} and {{Crystallinity}}},
  author = {Strachan, Clare J. and Taday, Philip F. and Newnham, David A. and Gordon, Keith C. and Zeitler, J.Axel and Pepper, Michael and Rades, Thomas},
  year = 2005,
  journal = {Journal of Pharmaceutical Sciences},
  volume = {94},
  pages = {837--846},
  doi = {10.1002/jps.20281}
}

@article{singh2012improved,
  title = {Improved {{Mode Assignment}} for {{Molecular Crystals Through Anisotropic Terahertz Spectroscopy}}},
  author = {Singh, Rohit and George, Deepu Koshy and Benedict, Jason B. and Korter, Timothy M. and Markelz, Andrea G.},
  year = 2012,
  journal = {The Journal of Physical Chemistry A},
  volume = {116},
  pages = {10359--10364},
  doi = {10.1021/jp307288r}
}

@article{jazbinsek2019organic,
  title = {Organic {{Crystals}} for {{THz Photonics}}},
  author = {Jazbinsek, Mojca and Puc, Uros and Abina, Andreja and Zidansek, Aleksander},
  year = 2019,
  journal = {Applied Sciences},
  volume = {9},
  pages = {882},
  doi = {10.3390/app9050882}
}

@article{li2026terahertz,
  title = {Terahertz Fingerprints of {{BNA}} Crystal: {{Anisotropic}} Absorption of Low-Frequency Modes and Its Impact on Terahertz Generation Efficiency},
  shorttitle = {Terahertz Fingerprints of {{BNA}} Crystal},
  author = {Li, Yin and Li, Jiaqing and Hu, Jun and Zou, Liner and Yang, Shimin and Zhong, Changqing and Dai, Guohong and Shen, Yun},
  year = 2026,
  journal = {Spectrochimica Acta Part A: Molecular and Biomolecular Spectroscopy},
  volume = {347},
  pages = {127038},
  doi = {10.1016/j.saa.2025.127038}
}

@article{surana2018benzophenone,
  title = {Benzophenone: A Ubiquitous Scaffold in Medicinal Chemistry},
  shorttitle = {Benzophenone},
  author = {Surana, Khemchand and Chaudhary, Bharatkumar and Diwaker, Monika and Sharma, Satyasheel},
  year = 2018,
  journal = {MedChemComm},
  volume = {9},
  pages = {1803--1817},
  doi = {10.1039/C8MD00300A}
}

@article{frazier1987secondharmonic,
  title = {Second-Harmonic Generation in Aromatic Organic Compounds},
  author = {Frazier, C. C. and Chauchard, E. A. and Lee, Chi H. and Cockerham, M. P.},
  year = 1987,
  journal = {Journal of the Optical Society of America B},
  volume = {4},
  pages = {1899},
  doi = {10.1364/JOSAB.4.001899}
}

@inproceedings{guha1988phasematched,
  title = {Phase-{{Matched Second Harmonic Generation In}} 4-{{Aminobenzophenone Crystal}}},
  booktitle = {32nd {{Annual Technical Symposium}}},
  author = {Guha, Shekhar and Frazier, Claude C. and Chen, Wenpeng},
  editor = {Khanarian, Garo},
  year = 1988,
  pages = {89},
  doi = {10.1117/12.948219}
}

@article{oudar1977hyperpolarizabilities,
  title = {Hyperpolarizabilities of the Nitroanilines and Their Relations to the Excited State Dipole Moment},
  author = {Oudar, J. L. and Chemla, D. S.},
  year = 1977,
  journal = {The Journal of Chemical Physics},
  volume = {66},
  pages = {2664--2668},
  doi = {10.1063/1.434213}
}

@article{marder1994large,
  title = {Large {{First Hyperpolarizabilities}} in {{Push-Pull Polyenes}} by {{Tuning}} of the {{Bond Length Alternation}} and {{Aromaticity}}},
  author = {Marder, Seth R. and Cheng, Lap-Tak and Tiemann, Bruce G. and Friedli, Andrienne C. and {Blanchard-Desce}, Mireille and Perry, Joseph W. and Skindh{\o}j, J{\o}rgen},
  year = 1994,
  journal = {Science},
  volume = {263},
  pages = {511--514},
  doi = {10.1126/science.263.5146.511}
}

@article{araujo2024unveiling,
  title = {Unveiling Nonlinear Optical Behavior in Benzophenone and Benzophenone Hydrazone Derivatives},
  author = {Ara{\'u}jo, Raiane S. and Abeg{\~a}o, Luis M. G. and Ribeiro, Carlos E. and Rodrigues Jr, Jos{\'e} J. and Valle, Marcelo S. and Alencar, M{\'a}rcio A. R. C.},
  year = 2024,
  journal = {Applied Physics B},
  volume = {130},
  pages = {124},
  doi = {10.1007/s00340-024-08258-1}
}

@article{shibata2014glass,
  title = {Glass Transition Dynamics of Anti-Inflammatory Ketoprofen Studied by {{Raman}} Scattering and Terahertz Time-Domain Spectroscopy},
  author = {Shibata, Tomohiko and Igawa, Hikaru and Kim, Tae Hyun and Mori, Tatsuya and Kojima, Seiji},
  year = 2014,
  journal = {Journal of Molecular Structure},
  volume = {1062},
  pages = {185--188},
  doi = {10.1016/j.molstruc.2014.01.050}
}

@article{fleischer1968crystal,
  title = {Crystal Structure of Benzophenone},
  author = {Fleischer, Everly B. and Sung, Nako and Hawkinson, Stuart},
  year = 1968,
  journal = {The Journal of Physical Chemistry},
  volume = {72},
  pages = {4311--4312},
  doi = {10.1021/j100858a065}
}

@article{kutzke2000metastable,
  title = {Metastable {$\beta$}-Phase of Benzophenone: Independent Structure Determinations {\emph{via}} {{X}}-Ray Powder Diffraction and Single Crystal Studies},
  shorttitle = {Metastable {$\beta$}-Phase of Benzophenone},
  author = {Kutzke, Hartmut and Klapper, Helmut and Hammond, Robert B. and Roberts, Kevin J.},
  year = 2000,
  journal = {Acta Crystallographica Section B Structural Science},
  volume = {56},
  pages = {486--496},
  doi = {10.1107/S0108768100000355}
}

@article{wyncke1971spectres,
  title = {Spectres d'absorption Infrarouge (80{$^\circ$}{{K}}) de Cinq Cristaux Organiques Appartenant Au Syst\`eme Orthorhombique},
  author = {Wyncke, Bruno and Hadni, Armand},
  year = 1971,
  journal = {Spectrochimica Acta Part A: Molecular Spectroscopy},
  volume = {27},
  pages = {1929--1943},
  doi = {10.1016/0584-8539(71)80246-5}
}

@article{hineno1975farir,
  title = {Far-i.r. Spectra of Napthalene, Anthracene, Biphenyl, Diphenyl Ether, Diphenylamine, Diphenyl Sulfoxide, and Benzophenone at Liquid Helium Temperature},
  author = {Hineno, M. and Yoshinaga, H.},
  year = 1975,
  journal = {Spectrochimica Acta Part A: Molecular Spectroscopy},
  volume = {31},
  pages = {617--620},
  doi = {10.1016/0584-8539(75)80054-7}
}

@article{mathur1981farinfrared,
  title = {Far-{{Infrared Spectrum}} of {{Benzophenone}}},
  author = {Mathur, M. S. and Nelson, J. Bradley and Tabisz, G. C.},
  year = 1981,
  journal = {Spectroscopy Letters},
  volume = {14},
  pages = {339--346},
  doi = {10.1080/00387018108062592}
}

@article{ranson1972lowfrequency,
  title = {Low-Frequency Raman Spectrum of Benzophenone at 300 and 30{$^\circ$}{{K}}},
  author = {Ranson, P. and Peretti, P. and Rousset, Y. and Koningstein, J.A.},
  year = 1972,
  journal = {Chemical Physics Letters},
  volume = {16},
  pages = {396--398},
  doi = {10.1016/0009-2614(72)80301-4}
}

@article{ranson1975line,
  title = {Line Intensities and Interpretation of Low Frequency {{Raman}} Spectra of Benzophenone H10, and Benzophenone D10, at {{T}} = {{6K}}},
  author = {Ranson, P. and Peretti, P. and Tierce, R. and Rousset, Y.},
  year = 1975,
  journal = {Spectrochimica Acta Part A: Molecular Spectroscopy},
  volume = {31},
  pages = {1277--1281},
  doi = {10.1016/0584-8539(75)80184-X}
}

@article{blazevic1981vibrational,
  title = {The Vibrational Spectrum of the Benzophenone Molecule},
  author = {Bla{\v z}evi{\'c}, J. and Colombo, L.},
  year = 1981,
  journal = {Journal of Raman Spectroscopy},
  volume = {11},
  pages = {143--149},
  doi = {10.1002/jrs.1250110302}
}

@article{babkov2006raman,
  title = {Raman Spectra of Metastable Phase of Benzophenone},
  author = {Babkov, L. and Baran, J. and Davydova, N.A. and Mel'nik, V.I. and Uspenskiy, K.E.},
  year = 2006,
  journal = {Journal of Molecular Structure},
  volume = {792--793},
  pages = {73--77},
  doi = {10.1016/j.molstruc.2005.12.050}
}

@article{menard1973etude,
  title = {{Etude vibrationnelle et structurale de solides mol\'eculaires}},
  author = {Menard, C. and Mellier, A.},
  year = 1973,
  journal = {Spectrochimica Acta Part A: Molecular Spectroscopy},
  volume = {29},
  pages = {1273--1282},
  doi = {10.1016/0584-8539(73)80190-4}
}

@article{krivchikov2022role,
  title = {Role of {{Optical Phonons}} and {{Anharmonicity}} in the {{Appearance}} of the {{Heat Capacity Boson Peak}}-like {{Anomaly}} in {{Fully Ordered Molecular Crystals}}},
  author = {Krivchikov, Alexander I. and Je{\.z}owski, Andrezj and Szewczyk, Daria and Korolyuk, Oxsana A. and Romantsova, Olesya O. and Buravtseva, Lubov M. and Cazorla, Claudio and Tamarit, Josep Ll.},
  year = 2022,
  journal = {The Journal of Physical Chemistry Letters},
  volume = {13},
  pages = {5061--5067},
  doi = {10.1021/acs.jpclett.2c01224}
}

@inproceedings{jiang2007quantitative,
  title = {Quantitative Analysis of the Mixtures of Illicit Drugs Using Terahertz Time-Domain Spectroscopy},
  booktitle = {Photonics {{Asia}} 2007},
  author = {Jiang, Dejun and Zhao, Shusen and Shen, Jingling},
  editor = {Zhang, Cunlin and Zhang, Xi-Cheng},
  year = 2007,
  pages = {68400U},
  address = {Beijing, China},
  doi = {10.1117/12.755779}
}

@article{neu2018tutorial,
  title = {Tutorial: {{An}} Introduction to Terahertz Time Domain Spectroscopy ({{THz-TDS}})},
  shorttitle = {Tutorial},
  author = {Neu, Jens and Schmuttenmaer, Charles A.},
  year = 2018,
  journal = {Journal of Applied Physics},
  volume = {124},
  pages = {231101},
  publisher = {American Institute of Physics},
  doi = {10.1063/1.5047659}
}

@article{koch2023terahertz,
  title = {Terahertz Time-Domain Spectroscopy},
  author = {Koch, Martin and Mittleman, Daniel M. and Ornik, Jan and {Castro-Camus}, Enrique},
  year = 2023,
  journal = {Nature Reviews Methods Primers},
  volume = {3},
  pages = {48},
  publisher = {Nature Publishing Group},
  doi = {10.1038/s43586-023-00232-z},
  copyright = {2023 Springer Nature Limited}
}

@article{sasaki2016single,
  title = {Single Crystal Growth and Polarization Absorption Spectroscopy of Theophylline Anhydrous for Terahertz Vibrational Mode Assignment},
  author = {Sasaki, Tetsuo and Kambara, Ohki and Sakamoto, Tomoaki and Otsuka, Makoto and Nishizawa, Jun-ichi},
  year = 2016,
  journal = {Vibrational Spectroscopy},
  volume = {85},
  pages = {91--96},
  doi = {10.1016/j.vibspec.2016.04.003}
}

@article{arikawa2013review,
  title = {Review of {{Anisotropic Terahertz Material Response}}},
  author = {Arikawa, Takashi and Zhang, Qi and Ren, Lei and Belyanin, Alexey A. and Kono, Junichiro},
  year = 2013,
  journal = {Journal of Infrared, Millimeter, and Terahertz Waves},
  volume = {34},
  pages = {724--739},
  doi = {10.1007/s10762-013-0019-y},
  copyright = {http://www.springer.com/tdm}
}

@article{mosley2017terahertz,
  title = {Terahertz Spectroscopy of Anisotropic Materials Using Beams with Rotatable Polarization},
  author = {Mosley, C. D. W. and Failla, M. and Prabhakaran, D. and {Lloyd-Hughes}, J.},
  year = 2017,
  journal = {Scientific Reports},
  volume = {7},
  pages = {12337},
  doi = {10.1038/s41598-017-12568-0}
}

@article{kawahala2025shaping,
  title = {Shaping Terahertz Waves Using Anisotropic Shear Modes in a van Der {{Waals}} Mineral},
  author = {Kawahala, Nicolas M. and Matos, Daniel A. and De Oliveira, Raphaela and Longuinhos, Raphael and {Ribeiro-Soares}, Jenaina and Barcelos, Ingrid D. and Hernandez, Felix G. G.},
  year = 2025,
  journal = {npj 2D Materials and Applications},
  volume = {9},
  pages = {16},
  doi = {10.1038/s41699-025-00540-w},
}

@article{freitas2025optical,
  title = {Optical Analysis of {{3D}}-Printed Terahertz Waveplates from Common Thermoplastics},
  author = {Freitas, Gabriel F. and Roque, Lucas T. and Kawahala, Nicolas M. and Hernandez, Felix G. G.},
  year = 2026,
  journal = {Scientific Reports},
  volume = {16},
  pages = {2532},
  publisher = {Nature Publishing Group},
  doi = {10.1038/s41598-025-32267-5}
}

@article{reilly2013predicting,
  title = {Predicting Anisotropic Displacement Parameters Using Molecular Dynamics: Density Functional Theory plus Dispersion Modelling of Thermal Motion in Benzophenone},
  shorttitle = {Predicting Anisotropic Displacement Parameters Using Molecular Dynamics},
  author = {Reilly, Anthony M. and Wann, Derek A. and Gutmann, Matthias J. and Jura, Marek and Morrison, Carole A. and Rankin, David W. H.},
  year = 2013,
  journal = {Journal of Applied Crystallography},
  volume = {46},
  pages = {656--662},
  doi = {10.1107/S0021889813006225}
}

@article{dias2026optimizing,
  title = {Optimizing {{Aperture Geometry}} in {{THz-TDS}} for {{Accurate Spectroscopy}} of {{Quantum Materials}}},
  author = {Dias, Laura O. and Stefanato, Eduardo D. and Kawahala, Nicolas M. and Hernandez, Felix G. G.},
  year = 2026,
  journal = {Brazilian Journal of Physics},
  volume = {56},
  pages = {35},
  doi = {10.1007/s13538-025-01973-w}
}

@article{vanexter1989terahertz,
  title = {Terahertz Time-Domain Spectroscopy of Water Vapor},
  author = {{van Exter}, Martin and Fattinger, {\relax Ch}. and Grischkowsky, D.},
  year = 1989,
  journal = {Optics Letters},
  volume = {14},
  pages = {1128},
  doi = {10.1364/OL.14.001128}
}

@article{marulanda2025windowing,
  title = {Windowing in {{Terahertz Time-Domain Spectroscopy}}: {{Resolving Resonances}} in {{Thin-Film Samples}}},
  shorttitle = {Windowing in {{Terahertz Time-Domain Spectroscopy}}},
  author = {Marulanda, Esteban and Costa, Fernanda L. and Kawahala, Nicolas M. and Hernandez, Felix G. G.},
  year = 2025,
  journal = {Journal of Infrared, Millimeter, and Terahertz Waves},
  volume = {46},
  pages = {75},
  doi = {10.1007/s10762-025-01092-2}
}

@article{jepsen2019phase,
  title = {Phase {{Retrieval}} in {{Terahertz Time-Domain Measurements}}: A ``How to'' {{Tutorial}}},
  shorttitle = {Phase {{Retrieval}} in {{Terahertz Time-Domain Measurements}}},
  author = {Jepsen, Peter Uhd},
  year = 2019,
  journal = {Journal of Infrared, Millimeter, and Terahertz Waves},
  volume = {40},
  pages = {395--411},
  doi = {10.1007/s10762-019-00578-0}
}

\onecolumn
\counterwithout{figure}{section}
\counterwithout{table}{section}
\counterwithout{equation}{section}
\setcounter{section}{0}
\setcounter{figure}{0}
\setcounter{table}{0}
\setcounter{equation}{0}
\renewcommand{\thesection}{Note S\arabic{section}}
\renewcommand{\thefigure}{S\arabic{figure}}
\renewcommand{\thetable}{S\arabic{table}}
\renewcommand{\theequation}{S\arabic{equation}}

\thispagestyle{empty}
\begin{center}
{\large\bfseries Supplementary material\par}\vspace{1em}
{\Large\bfseries Anisotropic Terahertz Lattice Modes of $\alpha$-Benzophenone}\par\vspace{1.2em}
{\normalsize Raiane S. Araújo, Nicolas M. Kawahala, Ricardo K. Machado, Juan S. Rodríguez-Hernández, Felix G. G. Hernandez$^{*}$\par}\vspace{0.8em}
{\small\itshape Instituto de Física, Universidade de São Paulo, São Paulo, SP, 05508-090, Brazil\\}\vspace{0.5em}
{\small $^{*}$Corresponding author: felixggh@if.usp.br\par}
\end{center}

\vspace{0.4em}
{\small
    \noindent{\bfseries Contents}\par\vspace{0.3em}
    \noindent\begin{tabular}{@{}p{0.15\linewidth}p{0.81\linewidth}@{}}
        Note S1 & Data processing (Figs.~S1 and S2) \\
        Note S2 & Orientation dependence of the bands (Table~S1, Figs.~S3 and S4) \\
        Note S3 & Jones-matrix model (Figs.~S5 and S6) \\
        Note S4 & In-plane averages of the optical coefficients (Table~S2) \\
        Note S5 & Low-frequency Raman spectrum (Fig.~S7) \\
    \end{tabular}
\par}

\vspace{0.6em}


\clearpage
\section{Data processing}

\begin{figure}[h!]
    \centering
    \includegraphics[width=0.8\textwidth]{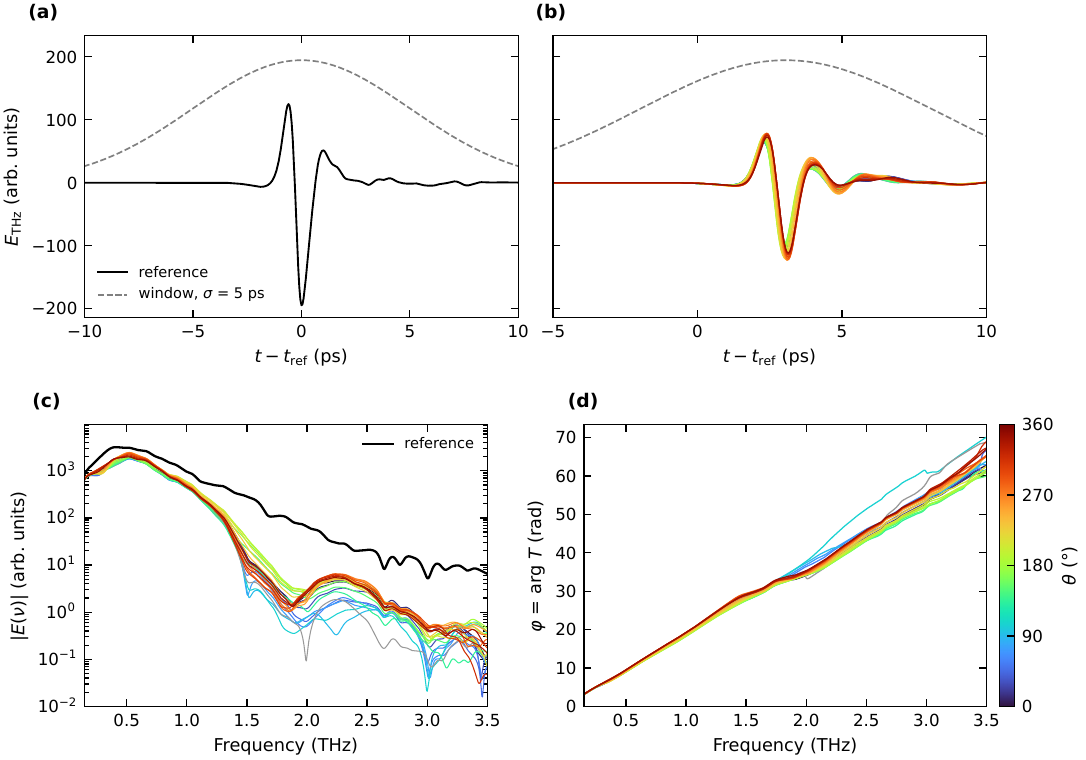}
    \caption{\textbf{Waveforms and complex transmission.} (a) Reference waveform with the Gaussian window ($\sigma = \qty{5}{\ps}$) centered on its main peak. (b) Sample waveforms at every orientation, with the same window centered on the sample peak. (c) Spectral amplitude of the reference and of the sample waveforms. (d) Unwrapped phase $\varphi$ of the complex transmission $T$. In (b)--(d), color indicates the orientation angle.}
    \label{fig:S1}
\end{figure}

\begin{figure}[h!]
    \centering
    \includegraphics[width=0.8\textwidth]{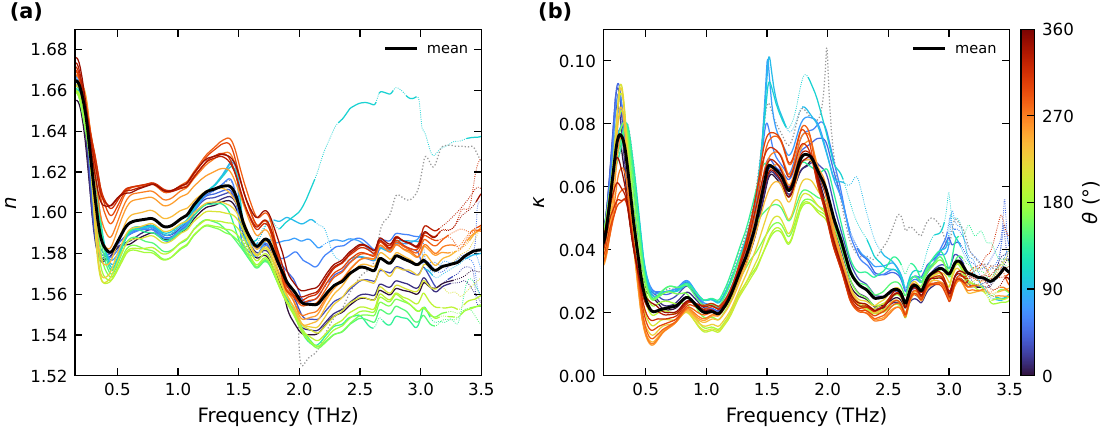}
    \caption{\textbf{Refractive index and extinction coefficient at every orientation.} (a) $n$ and (b) $\kappa$ obtained from Eqs.~(1) and (2) of the main text, color-coded by the orientation angle $\theta$, with their average over the orientations (black).}
    \label{fig:S2}
\end{figure}

Figure~\ref{fig:S1} shows the processing of the waveforms described in Section~2.3 of the main text. A Gaussian window ($\sigma = \qty{5}{\ps}$) is centered on the main peak of each waveform. The phase of $T$ was unwrapped from \qty{0.05}{\THz}, with its $2\pi$ offset fixed by a linear fit over 0.3--\qty{1.0}{\THz}. Figure~\ref{fig:S2} shows $n$ and $\kappa$ for every orientation.

\FloatBarrier
\section{Orientation dependence of the bands}

Table~\ref{tab:S_peaks} lists the frequency and value of the absorption maximum of bands I--V at every orientation, marked by the symbols of Fig.~2(c) of the main text.

\begin{figure}[H]
    \centering
    \includegraphics[width=0.75\textwidth]{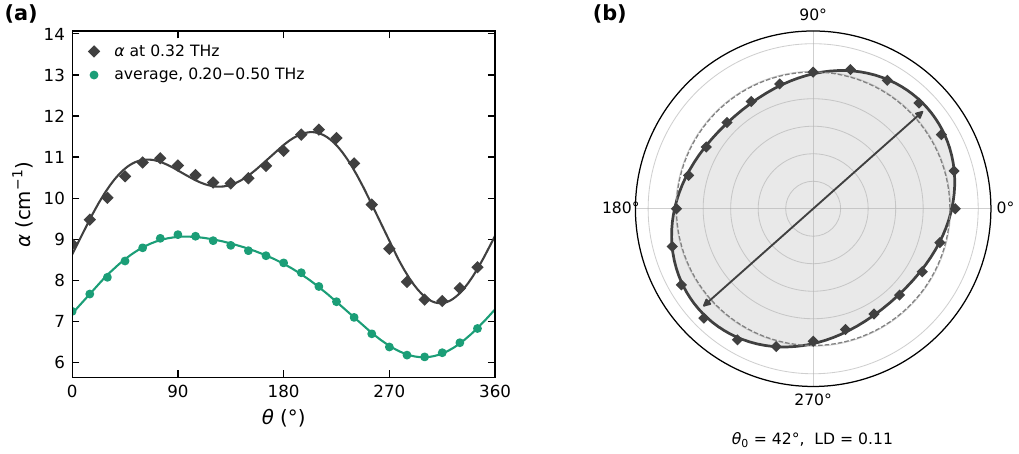}
    \caption{\textbf{Orientation dependence of band I.} (a) Absorption at \qty{0.32}{\THz} and averaged over 0.20--\qty{0.50}{\THz} versus the orientation angle $\theta$, with the fit of Eq.~(3) of the main text (lines). (b) Absorption at \qty{0.32}{\THz} after subtraction of the drift and \qty{360}{\degree}-periodic terms, with the fit; the dashed circle is the mean and the arrow marks the direction of maximum absorption $\theta_0$.}
    \label{fig:S3}
\end{figure}

Figure~\ref{fig:S3} shows the angular dependence of band I, whose maximum moves between 0.285 and \qty{0.365}{\THz} [Fig.~5(c) of the main text]. At \qty{0.32}{\THz} the absorption follows $\cos 2(\theta-\theta_0)$ [Fig.~\ref{fig:S3}(b)], but averaged over 0.20--\qty{0.50}{\THz} its LD falls to 0.03 [Fig.~\ref{fig:S3}(a)], so the modulation at a fixed frequency mostly reflects the shift of the band. In the Jones analysis [Eq.~(4) of the main text], the two eigenmodes peak at different frequencies, 0.300 and \qty{0.350}{\THz}.

\begin{figure}[p]
    \centering
    \includegraphics[width=0.86\textwidth]{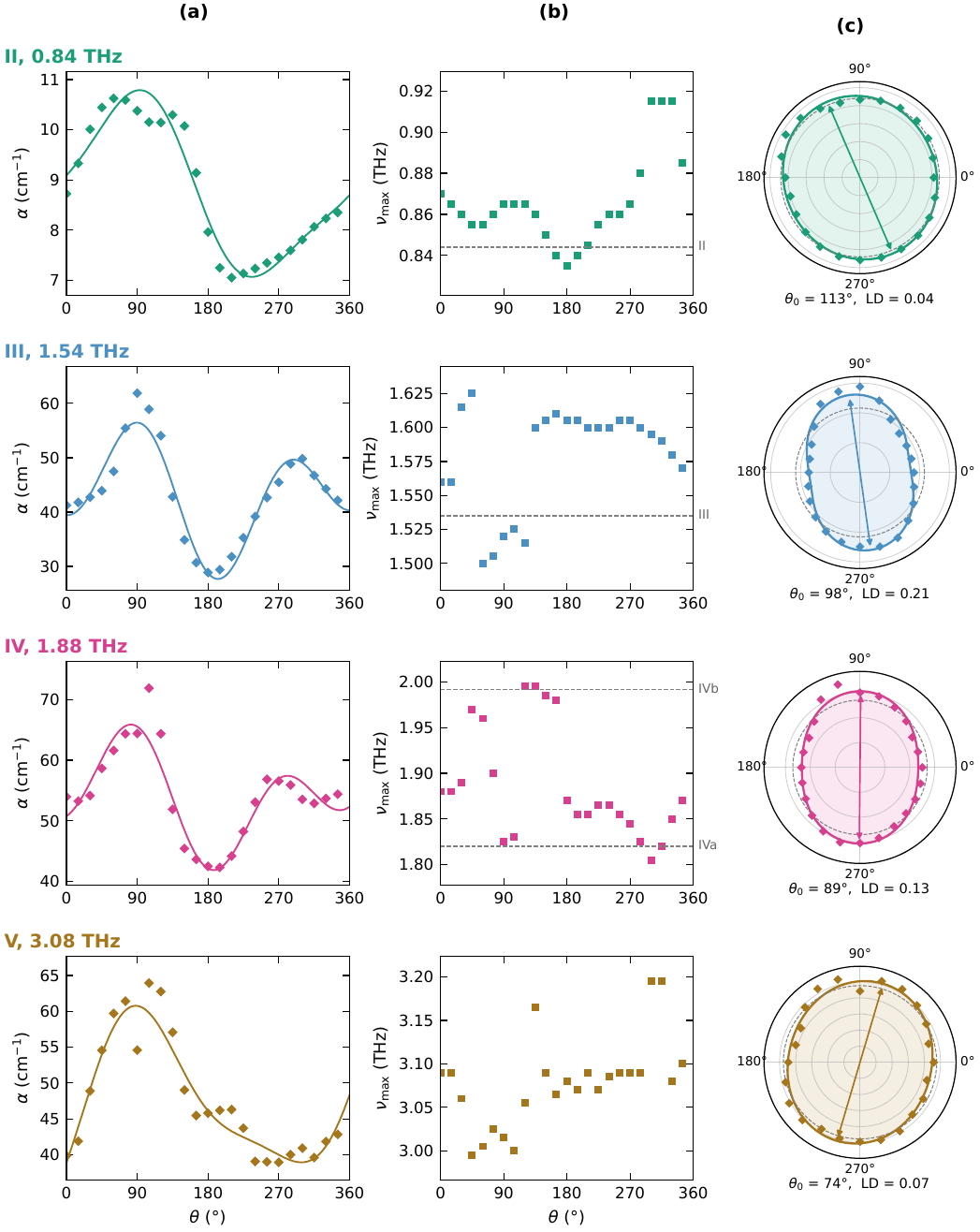}
    \caption{\textbf{Orientation dependence of bands II--V.} (a) Absorption at the band frequency versus the orientation angle $\theta$, with the fit of Eq.~(3) of the main text. (b) Frequency of the absorption maximum of each band (Table~\ref{tab:S_peaks}), with the oscillator frequencies as dashed lines (IV, split model). (c) Polar plots after subtraction of the drift and \qty{360}{\degree}-periodic terms; the dashed circle is the mean and the arrow marks the direction of maximum absorption $\theta_0$.}
    \label{fig:S4}
\end{figure}

Figure~\ref{fig:S4} applies the same analysis to bands II--V. At the band frequencies, $\theta_0$ and the LD agree with Table~1 of the main text within its uncertainties, and the LD averaged over each band stays close to its value at the band frequency (0.063, 0.204, 0.135 and 0.045), so none of these bands shifts systematically with the orientation. The maxima of bands II and V vary irregularly, between 0.835 and \qty{0.915}{\THz} and between 2.995 and \qty{3.195}{\THz}, respectively.

Band III peaks at 1.500--\qty{1.525}{\THz} for $\theta = 60$--\qty{120}{\degree} and at 1.560--\qty{1.625}{\THz} at the other orientations, pulled toward band IV, whose maximum lies at 1.960--\qty{1.995}{\THz} for $\theta = 45$--\qty{60}{\degree} and 120--\qty{165}{\degree} and at 1.805--\qty{1.900}{\THz} elsewhere, close to the two components of the split model (1.82 and \qty{1.99}{\THz}). These groups of positions do not repeat after half a turn. The two Jones eigenmodes of bands II, IV and V peak within \qty{0.02}{\THz} of each other (for III, the weaker one is displaced to \qty{1.60}{\THz} by the tail of IV), and the models give an almost fixed maximum of band IV, at 1.875--\qty{1.885}{\THz} with six oscillators and 1.835--\qty{1.845}{\THz} with the split model, because its two components have close dipole directions (\qty{93}{\degree} and \qty{79}{\degree}). The jumps of bands III and IV thus reflect overlapping bands and noise near their flat tops.

Fitting Eq.~(3) of the main text without $\delta\alpha$, with the \qty{180}{\degree}-periodic term alone, changes the LD and $\theta_0$ at the band frequencies by less than 0.02 and \qty{8}{\degree} (I, 0.12 and \qty{41}{\degree}; III, 0.21 and \qty{98}{\degree}; IV, 0.13 and \qty{90}{\degree}), and makes their uncertainties 1.5--4 times larger.

\vfill
\vfill\vfill

\begin{table}[p]
    \centering
    \caption{Frequency $\nu_\mathrm{max}$ and value $\alpha_\mathrm{max}$ (\unit{\per\cm}) of the absorption maximum of bands I--V at every orientation $\theta$. Each maximum was searched within a fixed window: I, 0.20--\qty{0.45}{\THz}; II, 0.78--\qty{0.92}{\THz}; III, 1.42--\qty{1.65}{\THz}; IV, 1.75--\qty{2.10}{\THz}; V, 2.85--\qty{3.20}{\THz}.}
    \label{tab:S_peaks}
    \footnotesize\setlength{\tabcolsep}{2.6pt}
    \begin{tabular}{@{}rcccccccccc@{}}
        \toprule
        & \multicolumn{2}{c}{I} & \multicolumn{2}{c}{II} & \multicolumn{2}{c}{III} & \multicolumn{2}{c}{IV} & \multicolumn{2}{c}{V} \\
        \cmidrule(lr){2-3}\cmidrule(lr){4-5}\cmidrule(lr){6-7}\cmidrule(lr){8-9}\cmidrule(l){10-11}
        $\theta$ ($^\circ$) & $\nu_\mathrm{max}$ & $\alpha_\mathrm{max}$ & $\nu_\mathrm{max}$ & $\alpha_\mathrm{max}$ & $\nu_\mathrm{max}$ & $\alpha_\mathrm{max}$ & $\nu_\mathrm{max}$ & $\alpha_\mathrm{max}$ & $\nu_\mathrm{max}$ & $\alpha_\mathrm{max}$ \\
        \midrule
        0 & 0.295 & 9.1 & 0.870 & 8.9 & 1.560 & 41.4 & 1.880 & 54.0 & 3.090 & 40.0 \\
        15 & 0.285 & 10.0 & 0.865 & 9.5 & 1.560 & 41.9 & 1.880 & 53.3 & 3.090 & 42.0 \\
        30 & 0.285 & 10.6 & 0.860 & 10.1 & 1.615 & 43.0 & 1.890 & 54.2 & 3.060 & 49.3 \\
        45 & 0.290 & 11.0 & 0.855 & 10.5 & 1.625 & 44.0 & 1.970 & 61.9 & 2.995 & 55.2 \\
        60 & 0.310 & 10.9 & 0.855 & 10.7 & 1.500 & 50.4 & 1.960 & 66.0 & 3.005 & 63.2 \\
        75 & 0.335 & 11.1 & 0.860 & 10.7 & 1.505 & 63.3 & 1.900 & 64.6 & 3.025 & 66.5 \\
        90 & 0.350 & 11.4 & 0.865 & 10.5 & 1.520 & 64.4 & 1.825 & 64.8 & 3.015 & 64.8 \\
        105 & 0.360 & 11.8 & 0.865 & 10.3 & 1.525 & 59.5 & 1.830 & 73.0 & 3.000 & 73.2 \\
        120 & 0.365 & 11.9 & 0.865 & 10.3 & 1.515 & 54.9 & 1.995 & 87.0 & 3.055 & 63.7 \\
        135 & 0.360 & 11.7 & 0.860 & 10.4 & 1.600 & 43.2 & 1.995 & 54.8 & 3.165 & 63.4 \\
        150 & 0.355 & 11.4 & 0.850 & 10.1 & 1.605 & 36.2 & 1.985 & 46.5 & 3.090 & 49.2 \\
        165 & 0.345 & 11.2 & 0.840 & 9.1 & 1.610 & 32.5 & 1.980 & 43.7 & 3.065 & 45.8 \\
        180 & 0.330 & 11.2 & 0.835 & 8.0 & 1.605 & 30.8 & 1.870 & 42.5 & 3.080 & 45.8 \\
        195 & 0.320 & 11.5 & 0.840 & 7.2 & 1.605 & 31.4 & 1.855 & 42.6 & 3.070 & 46.3 \\
        210 & 0.310 & 11.8 & 0.845 & 7.1 & 1.600 & 33.8 & 1.855 & 44.4 & 3.090 & 46.4 \\
        225 & 0.310 & 11.6 & 0.855 & 7.2 & 1.600 & 37.2 & 1.865 & 48.4 & 3.070 & 43.9 \\
        240 & 0.315 & 10.9 & 0.860 & 7.3 & 1.600 & 41.1 & 1.865 & 53.3 & 3.085 & 39.1 \\
        255 & 0.320 & 9.8 & 0.860 & 7.5 & 1.605 & 44.8 & 1.855 & 58.0 & 3.090 & 39.1 \\
        270 & 0.335 & 8.9 & 0.865 & 7.6 & 1.605 & 47.4 & 1.845 & 59.2 & 3.090 & 39.1 \\
        285 & 0.345 & 8.3 & 0.880 & 7.9 & 1.600 & 50.5 & 1.825 & 60.4 & 3.090 & 40.1 \\
        300 & 0.350 & 8.0 & 0.915 & 8.4 & 1.595 & 50.8 & 1.805 & 58.9 & 3.195 & 45.7 \\
        315 & 0.345 & 7.9 & 0.915 & 8.8 & 1.590 & 47.3 & 1.820 & 55.9 & 3.195 & 44.1 \\
        330 & 0.340 & 7.9 & 0.915 & 8.8 & 1.580 & 44.6 & 1.850 & 54.8 & 3.080 & 41.8 \\
        345 & 0.320 & 8.3 & 0.885 & 8.6 & 1.570 & 42.4 & 1.870 & 54.6 & 3.100 & 43.1 \\
        \bottomrule
    \end{tabular}
\end{table}

\FloatBarrier
\section{Jones-matrix model}

At normal incidence, the crystal acts as a symmetric $2\times2$ Jones matrix with eigenmodes $k = a, b$ of complex refractive index $\tilde n_k = n_k + i\kappa_k$ and polarization $\mathbf v_k$, normalized as $\mathbf v_k^{\mathsf T}\mathbf v_k = 1$,
\begin{equation}
\mathbf{J} = \sum_{k=a,b} t_k\,\mathbf{v}_k\mathbf{v}_k^{\mathsf T},\qquad
t_k = \frac{4\tilde n_k}{(\tilde n_k+1)^2}\exp\!\left[i(\tilde n_k-1)\frac{\omega d}{c}\right],
\label{eq:S_J}
\end{equation}
for fields with time dependence $e^{-i\omega t}$, in which the permittivity is $\tilde n^2 = \varepsilon_1 + i\varepsilon_2$. For parallel emitter and detector, $T(\theta) = \hat{\mathbf u}_\theta^{\mathsf T}\mathbf J\,\hat{\mathbf u}_\theta$ with $\hat{\mathbf u}_\theta = (\cos\theta,\sin\theta)$, which gives Eq.~(4) of the main text with $A = (J_{xx}+J_{yy})/2$, $B = (J_{xx}-J_{yy})/2$ and $C = J_{xy}$. The factor $g(\theta) = e^{i\omega\tau_d(\theta/2\pi-1/2)}(1+u\cos\theta+v\sin\theta)$ accounts for the drift of the time origin ($\tau_d = \qty{0.113}{\ps}$ per turn) and for a \qty{360}{\degree}-periodic modulation, which cannot mimic a \qty{180}{\degree}-periodic anisotropy.

At each frequency, the transmissions measured over the rotation were fitted with Eq.~(4) of the main text (complex $A$, $B$, $C$, $u$ and $v$), weighted by the noise of each orientation, taken as at least \qty{0.3}{\percent} of $|T|$. The eigenmodes are
\begin{equation}
\begin{gathered}
t_{a,b} = A \pm q,\qquad q=\sqrt{B^2+C^2},\\
\mathbf{v}_a \propto (B+q,\;C),\qquad \mathbf{v}_b \propto (-C,\;B+q),
\end{gathered}
\label{eq:S_eig}
\end{equation}
with the sign of $q$ chosen for continuity in frequency. Each $t_k$ was inverted exactly with Eq.~\eqref{eq:S_J} by Newton iteration, and the tensor was reconstructed as $\boldsymbol\varepsilon = \sum_k \tilde n_k^2\,\mathbf v_k\mathbf v_k^{\mathsf T}$. The absorption axis $\theta_a$ of the main text is the direction of the larger principal value of $\varepsilon_2$. At bands III and IV it lies within \qty{1}{\degree} of the more absorbing eigenmode, whereas at band I, where the birefringence is largest, the two directions differ (\qty{18}{\degree} and \qty{31}{\degree}). Uncertainties are from a jackknife over the orientations, with the anisotropy amplitude corrected for noise bias.

\begin{figure}[H]
    \centering
    \includegraphics[width=0.9\textwidth]{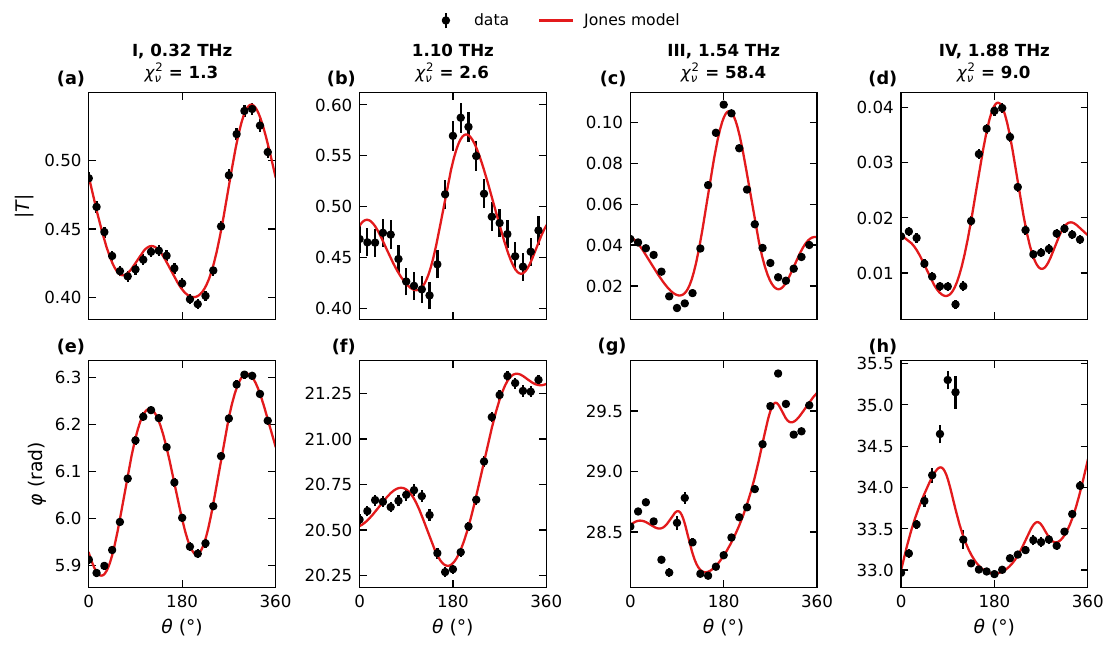}
    \caption{\textbf{Jones-matrix fit of the complex transmission.} Modulus (top) and unwrapped phase (bottom) of $T(\theta)$ at band I (\qty{0.32}{\THz}), at \qty{1.10}{\THz} (between the bands) and at bands III (\qty{1.54}{\THz}) and IV (\qty{1.88}{\THz}), with the fit of Eq.~(4) of the main text (line) and its reduced $\chi^2_\nu$. Error bars give the noise of each orientation.}
    \label{fig:S5}
\end{figure}

\begin{figure}[H]
    \centering
    \includegraphics[width=0.9\textwidth]{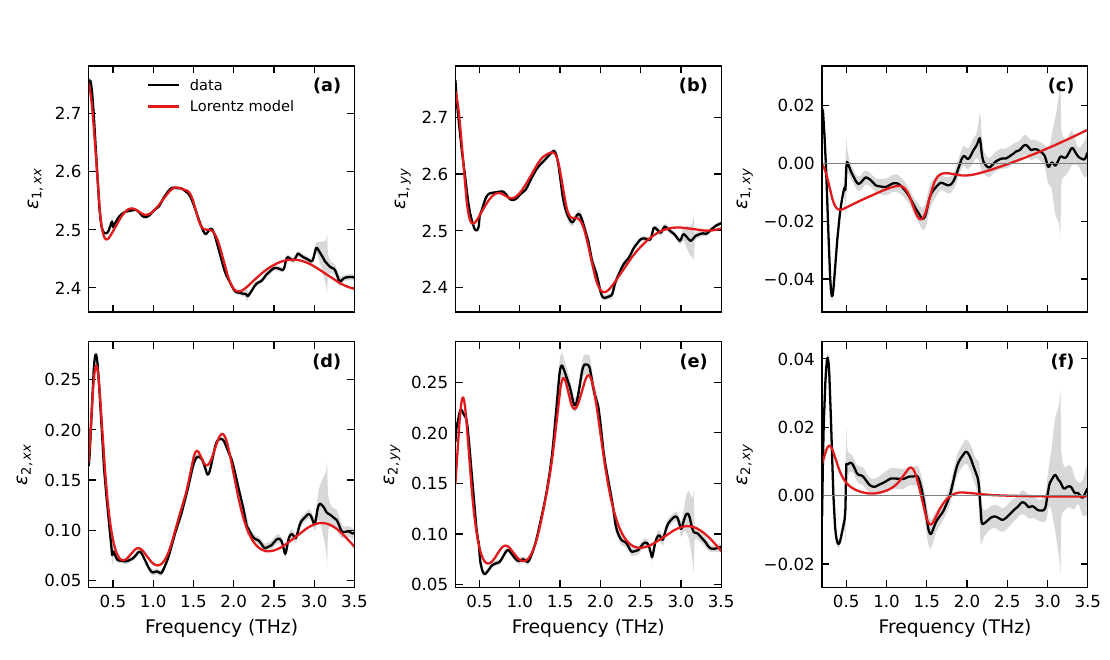}
    \caption{\textbf{In-plane permittivity tensor and tensorial Lorentz model.} Real (a--c) and imaginary (d--f) parts of $\varepsilon_{xx}$, $\varepsilon_{yy}$ and $\varepsilon_{xy}$ in the laboratory frame ($x$ along the incident field at $\theta = 0$) from the Jones analysis (black; shaded, $\pm1\sigma$), with the six-oscillator model of Eq.~(5) of the main text fitted between 0.2 and \qty{3.5}{\THz} (red line).}
    \label{fig:S6}
\end{figure}

Figure~\ref{fig:S5} shows the fit at band I, between the bands and at bands III and IV. At 0.32 and \qty{1.10}{\THz} the model follows $|T|$ and $\varphi$ closely ($\chi^2_\nu = 1.3$ and 2.6). At bands III and IV, where $|T|$ falls to 1--\qty{10}{\percent}, it reproduces the \qty{180}{\degree}-periodic modulation, but the residuals exceed the noise ($\chi^2_\nu = 58$ and 9), mainly in the phase near the absorption maximum ($\theta \approx 60$--\qty{120}{\degree}). Figure~\ref{fig:S6} compares the tensor with the six-oscillator Lorentz model of Eq.~(5) of the main text. The model reproduces $\varepsilon_{xx}$ and $\varepsilon_{yy}$ except for narrow features above \qty{2.5}{\THz}, and deviates from $\varepsilon_{xy}$ below \qty{0.5}{\THz}, where the split model places two nearly orthogonal components of band I, and near \qty{2.0}{\THz}, on the high-frequency flank of band IV.

The model takes the anisotropy as uniform over the probed region and assumes no multiple reflections within the time window. A nonuniform absorption across the \qty{3}{\mm} aperture enters through the \qty{360}{\degree}-periodic factor of $g(\theta)$, which is weak at band I ($|u|, |v| \le 0.1$) and large at bands III--V (up to 0.7). Because the products of the \qty{360}{\degree}- and \qty{180}{\degree}-periodic terms contain only odd harmonics, $A$, $B$ and $C$ are nearly independent of $u$ and $v$ when the orientations cover a full turn. The results were checked in two ways: (i) fitting only the central term ($u = v = 0$) gives $\mathrm{LD_{eig}} = 0.10$, 0.18 and 0.19 at bands I, III and IV, with the same eigenmode directions within \qty{2}{\degree} and uncertainties 2--7 times larger; and (ii) removing the \qty{360}{\degree}-periodic term without a model, from the sum of $T(\theta)$ and $T(\theta+\qty{180}{\degree})$ after correction of the drift, gives the same directions and $\mathrm{LD_{eig}}$ within the uncertainties, except at band IV (0.20). The retardance-corrected dichroism of band IV is therefore 0.16--0.20, depending on the treatment of the \qty{360}{\degree}-periodic term, and that of band III 0.18--0.21. Optical activity, allowed in $P2_12_12_1$, would add an antisymmetric term to $\mathbf J$, which does not contribute to $T(\theta)$ in this geometry.

\section{In-plane averages of the optical coefficients}

Table~\ref{tab:S_props} lists the refractive index $n$, extinction coefficient $\kappa$, absorption coefficient $\alpha$, permittivity $\varepsilon_1 + i\varepsilon_2$ and loss tangent $\tan\delta = \varepsilon_2/\varepsilon_1$, averaged over two orthogonal in-plane directions, at the band frequencies and between the bands. Between 0.5 and \qty{1.1}{\THz}, $n = 1.59$--$1.60$, $\alpha = 5$--\qty{9}{\per\cm} and $\tan\delta = 0.026$--$0.032$. At bands III and IV, $\alpha$ increases to 44--\qty{56}{\per\cm} and $\tan\delta$ to about 0.09, while $n$ decreases across band IV from 1.587 at \qty{1.60}{\THz} to 1.546 at \qty{2.11}{\THz}.

\begin{table}[H]
\centering
\caption{Optical coefficients of $\alpha$-benzophenone at room temperature, averaged over two orthogonal in-plane directions, at the band frequencies and between the bands.}
\label{tab:S_props}
\small
\begin{tabular}{@{}lccccccc@{}}
\toprule
$\nu$ (THz) & Band & $n$ & $\kappa$ & $\alpha$ (\unit{\per\cm}) & $\varepsilon_1$ & $\varepsilon_2$ & $\tan\delta$ \\
\midrule
0.32 & I   & 1.607 & 0.073 & 9.8  & 2.577 & 0.236 & 0.091 \\
0.50 & --- & 1.586 & 0.025 & 5.2  & 2.515 & 0.079 & 0.031 \\
0.84 & II  & 1.595 & 0.025 & 8.9  & 2.545 & 0.081 & 0.032 \\
1.00 & --- & 1.596 & 0.021 & 8.6  & 2.548 & 0.066 & 0.026 \\
1.34 & --- & 1.613 & 0.040 & 22.5 & 2.601 & 0.129 & 0.050 \\
1.54 & III & 1.595 & 0.068 & 44.2 & 2.541 & 0.218 & 0.086 \\
1.88 & IV  & 1.565 & 0.072 & 56.4 & 2.445 & 0.224 & 0.092 \\
2.50 & --- & 1.568 & 0.028 & 29.2 & 2.459 & 0.088 & 0.036 \\
3.00 & --- & 1.572 & 0.034 & 42.2 & 2.470 & 0.106 & 0.043 \\
3.08 & V   & 1.573 & 0.039 & 50.5 & 2.473 & 0.123 & 0.050 \\
\bottomrule
\end{tabular}
\end{table}

\FloatBarrier
\section{Low-frequency Raman spectrum}

The Raman spectrum was collected at room temperature over \num{20}--\qty{700}{\per\cm} with an XploRA Plus spectrometer (Horiba Scientific), using \qty{785}{\nm} excitation attenuated to \qty{10}{\percent} of the nominal laser power, a 50$\times$ long-working-distance objective, a \num{1800}~grooves\,\unit{\per\mm} grating, and a Syncerity OE CCD detector. The spectral resolution was \qty{1.1}{\per\cm}, and the wavenumber scale was calibrated against the \qty{521}{\per\cm} line of silicon. The crystal was placed flat on the microscope stage, and the spectrum was acquired in five accumulations of \qty{25}{\s} each.

\begin{figure}[htbp]
    \centering
    \includegraphics[width=\textwidth]{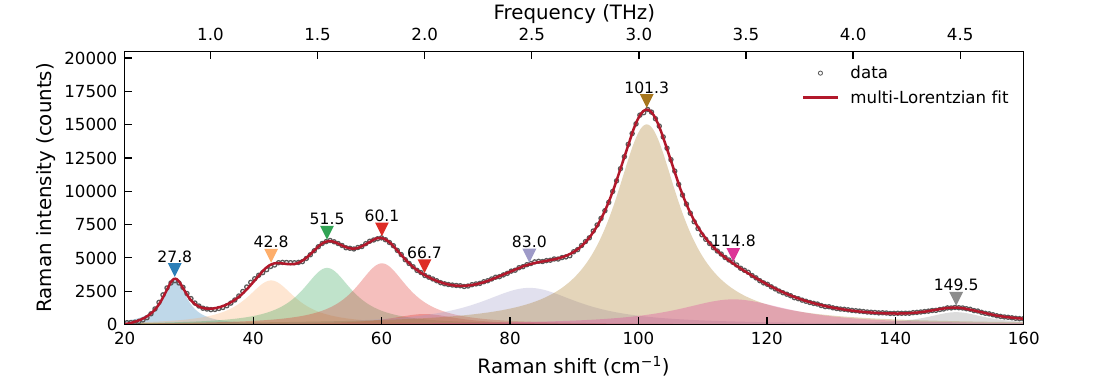}
    \caption{\textbf{Low-frequency Raman spectrum of the crystal.} Measured spectrum (circles) with the nine-component Lorentzian fit (line) and its components (shaded); triangles mark the fitted lines, with their positions in \unit{\per\cm}. The top axis gives the frequency in THz.}
    \label{fig:S7}
\end{figure}

Figure~\ref{fig:S7} shows the spectrum between \num{20} and \qty{160}{\per\cm}. The region between \num{20} and \qty{175}{\per\cm} was fitted with a sum of nine Lorentzian profiles on a linear baseline ($R^2 = 0.9997$), which places lines at 27.8, 42.8, 51.5, 60.1, 66.7, 83.0, 101.3, 114.8 and \qty{149.5}{\per\cm}, the strongest at \qty{101.3}{\per\cm} in this scattering geometry. The lines at 27.8, 51.5, 60.1, 66.7, 83.0 and \qty{114.8}{\per\cm} lie close to the external lattice modes reported at \qty{300}{\kelvin} at 28, 54, 61, 69, 85 and \qty{116}{\per\cm}, respectively~\cite{ranson1972lowfrequency}. The line at \qty{42.8}{\per\cm} falls between the reported bands at 41 and \qty{45}{\per\cm}, and the one at \qty{101.3}{\per\cm} between those at 97 and \qty{104}{\per\cm}, while the line at \qty{149.5}{\per\cm} is close to the band at \qty{153}{\per\cm} reported for the $\alpha$ phase~\cite{babkov2006raman}.

The low-frequency Raman spectrum is consistent with the stable $\alpha$ phase of benzophenone and was used as a reference for assigning the THz lattice modes. Table~2 of the main text compares these lines with the THz oscillators. Band III also agrees with its Raman line in width (9.5 and \qty{9.6}{\per\cm}), whereas band II is three times broader than its Raman counterpart (14.6 and \qty{4.6}{\per\cm}), which makes it the least certain correspondence.

\FloatBarrier

\end{document}